\documentclass[aps,prx,reprint,superscriptaddress,amsmath,amssymb]{revtex4-2}

\usepackage{graphicx}
\usepackage{placeins}
\usepackage{adjustbox}
\graphicspath{{figures/}}
\usepackage{tikz}
\usetikzlibrary{arrows.meta,positioning,decorations.pathreplacing}

\definecolor{cfmblue}{HTML}{0077BB}
\definecolor{mdnorange}{HTML}{EE7733}
\definecolor{inputgrey}{HTML}{777777}
\newcommand{\slab}[6]{
  \fill[#5!28!white] (#1,#2) rectangle ++(#3,#4);
  \fill[#5!52!white] (#1+#3,#2) -- ++(1.5,1.5) -- ++(0,#4) -- ++(-1.5,-1.5) -- cycle;
  \fill[#5!14!white] (#1,#2+#4) -- ++(1.5,1.5) -- ++(#3,0) -- ++(-1.5,-1.5) -- cycle;
  \draw[#5!80!black, line width=0.35pt] (#1,#2) rectangle ++(#3,#4);
  \draw[#5!80!black, line width=0.35pt] (#1+#3,#2) -- ++(1.5,1.5) -- ++(0,#4) -- ++(-1.5,-1.5);
  \draw[#5!80!black, line width=0.35pt] (#1,#2+#4) -- ++(1.5,1.5) -- ++(#3,0);
  \node[font=\footnotesize, align=center, text=black] at (#1+#3/2,#2+#4/2) {#6};}
\usepackage[colorlinks=true,linkcolor=blue,citecolor=blue,urlcolor=blue]{hyperref}

\usepackage{algorithm}
\usepackage{algpseudocode}

\newcommand{\crpsratio}{\ensuremath{\mathrm{CRPS}/\mathrm{CRPS}_{\mathrm{floor}}}}

\begin{document}

\title{Fast Scalable Generative Surrogates for Parton-to-Reconstructed Jet Simulation on CMS Open Data}

\author{Chaitanya Dumbre}
\email{chaidumb04@gmail.com}
\affiliation{School of Computer Science and Engineering, MIT World Peace University, Pune, India}

\author{Sourabh Dube}
\email{sdube@iiserpune.ac.in}
\affiliation{Department of Physics, Indian Institute of Science Education and Research (IISER), Pune, India}

\date{\today}

\begin{abstract}
We present two conditional generative surrogates that map a hard-process parton directly to its reconstructed jet, replacing the parton shower, hadronization, detector simulation, and jet reconstruction with one network that runs in large batches on a GPU.
One is a Conditional Flow Matching (CFM) model and the other a Mixture Density Network (MDN).
Both take the parton's kinematics and flavor and the event's pileup, return the jet four-vector, and are trained on 8.6 million matched parton-to-jet pairs from CMS Open Data QCD simulation ($50 \le p_T^{\mathrm{parton}} < 1000$~GeV).
On a single consumer GPU the MDN generates about 2.3 million jets per second and the CFM 16,000 to 64,000 (100 to 25 solver steps).
The two models do not differ resolvably in per-jet conditional skill.
The CFM matches the response, the mass marginals, and every per-jet physics trend close to the truth-vs-truth noise floor.
The MDN sits at 4.7 to 6.0 times the floor on these marginals, places 2.6\% of its samples outside the $\Delta R < 0.2$ matching disk (0.6\% for the CFM), and breaks down above 2 to 3~TeV, where the CFM degrades slowly out to 6.5~TeV.
Neither model carries the correlations between the jets of an event.
On zero-shot $Z \to q\bar{q}$ both place the dijet mass mode at $m_Z$ but widen $m_{jj}/m_{q\bar{q}}$ by $1.24\times$, matching their $1.22\times$ widening on QCD.
Optimal transport (OT) noise-to-target pairing can remove conditioning, with minibatch OT retaining 23.4\% of the $p_T$ response skill, and global calibration misses the partial losses that calibration within conditioning cells catches.
Normalized CFM backbones give small gains, while an unnormalized SwiGLU network does not train.
The surrogates are meant for quick phenomenological studies and not as a replacement for full simulation.
\end{abstract}

\maketitle

\section{Introduction}
\label{sec:intro}

Full event simulation requires a significant amount of computational resources~\cite{albrecht_roadmap_2019, adelmann_new_2022}.
Before a quark or gluon from the hard scatter reaches an analysis as a reconstructed jet, it is evolved through a parton shower, hadronized into stable particles, propagated through a detector simulation, and clustered by a jet reconstruction algorithm.
When a study only needs the four-vectors of the reconstructed jets, a one-step surrogate can bypass that whole chain.
It maps a hard-process parton's kinematics and flavor and the event's pileup directly to the reconstructed jet, and it runs in large batches on a GPU.

Per object, this is a small conditional density estimation problem.
The model learns the four-dimensional density of the jet's kinematic residuals given a 26-dimensional conditioning vector that describes the parton and the pileup.
While surrogates such as those of Refs.~\cite{vaselli_flashsim_2024, vaselli_endtoend_2024} map generator-level objects to reconstructed ones, starting from the hard-process parton additionally bypasses the parton shower and hadronization.
We see such a map as a tool for quick phenomenological studies and prototyping where full simulation is too slow, for example in large scans of the parameter space of supersymmetric models~\cite{atlas_summary_2015, cms_phenomenological_2016}.
It trades accuracy for speed, and it is not a replacement for full simulation in a measurement or a search.

We build two such surrogates from standard components, a Conditional Flow Matching (CFM) model~\cite{lipman_flow_2023, tong_improving_2024} and a Mixture Density Network (MDN)~\cite{bishop_mixture_1994}, and we claim no new architecture.
Both are trained on the $80\%$ training split of $10{,}762{,}714$ matched parton-to-reconstructed-jet pairs~\cite{dumbre_estimating_2026} from CMS~\cite{collaboration_cms_2008} Open Data QCD simulation~\cite{cms_collaboration_qcd_pt-15to7000_tunecp5_flat2018_13tev_pythia8runiisummer20ul16nanoaodv9-106x_mcrun2_asymptotic_v17-v1nanoaodsim_2024} ($50 \le p_T^{\mathrm{parton}} < 1000$~GeV), with one shared training recipe and three random seeds.
In a companion study~\cite{dumbre_estimating_2026}, both model families agreed with a model-free $k$-nearest-neighbor estimate of the per-jet skill that this conditioning allows.
We score them with the per-jet Continuous Ranked Probability Score (CRPS)~\cite{Scoring_Rules_for_Continuous_Probability_Distributions, gneiting_strictly_2007}, as a skill relative to the marginal distribution~\cite{dumbre_estimating_2026}, and with calibration~\cite{gneiting_probabilistic_2007}, two-sample distances~\cite{kansal_evaluating_2023} and 13 jet-physics tests, each against a truth-vs-truth noise floor.
We also apply them without retraining to $544{,}722$ $Z \to q\bar{q}$ events~\cite{cms_collaboration_zjetstoqq_ht-200to400_tunecp5_13tev_madgraphmlm-pythia8_2024} and to partons beyond the training range of the original dataset, from 14.6~GeV to 6.5~TeV.
Two ablations vary the noise-to-target coupling of the CFM~\cite{tong_improving_2024, pooladian_multisample_2023} and the network backbone of both families.

Our main findings are:
\begin{itemize}
    \item \textbf{Two fast surrogates.} On one GPU the MDN generates a jet in $0.44~\mu$s and the CFM in $16$ to $62~\mu$s (25 to 100 solver steps), which is about 2.3 million and 16,000 to 64,000 jets per second. The two do not differ resolvably in conditional skill. The CFM is at the truth-vs-truth floor on the response and mass marginals and on every per-jet trend test. The MDN is at $4.7$ to $6.0$ times the floor on those marginals and places 2.6\% of its samples outside the $\Delta R < 0.2$ matching disk, against 0.6\% for the CFM.

    \item \textbf{Measured limits.} Sampling each jet on its own misses the correlations between the jets of an event. The distribution of the per-event ratio $m_{jj}(\mathrm{jets})/m_{jj}(\mathrm{partons})$ is $1.22\times$ wider than in truth on QCD dijets and $1.24\times$ wider on zero-shot $Z \to q\bar{q}$, where the dijet mass mode still sits at $m_Z$. Above the training range the CFM degrades slowly out to 6.5~TeV, and the MDN breaks down above 2 to 3~TeV.

    \item \textbf{Coupling ablation.} Optimal transport (OT) noise-to-target pairing removes conditioning. Minibatch OT retains 23.4\% of the $p_T$ response skill, binned OT protects only the variables it bins, and no coupling trained on three seeds is resolvably better than independent pairing. Global calibration misses the partial losses, and calibration within cells of the conditioning catches them.

    \item \textbf{Backbone ablation.} Normalized CFM backbones give gains of up to 2.2\% of the $p_T$ skill of the MLP. An unnormalized SwiGLU~\cite{shazeer_glu_2020} velocity network does not train, and a SwiGLU MDN overfits.
\end{itemize}

Every limit we report is a property of this conditioning, this CMS simulation, and this training recipe.
Theory~\cite{Kerrigan_2024, Chemseddine_2024} and experiments on conditional image generation~\cite{cheng_curse_2025} show that unconditional OT distorts conditional flow matching, and we measure this on a physics surrogate.
We release the code, the trained checkpoints, and the evaluation samples.

\section{Background and Related Work}
\label{sec:related_work}

\paragraph{Flow matching and noise-to-target couplings.}
Conditional Flow Matching trains a continuous normalizing flow~\cite{chen2018neural} by regressing a neural velocity field onto the vector field of a prescribed probability path between a base noise distribution and the data, without simulating the flow during training~\cite{lipman_flow_2023}.
In each training batch, a coupling rule decides which noise draw is paired with which target.
Independent pairing draws the noise independently for each row.
Minibatch optimal transport (OT) couplings solve a transport assignment within the batch, exactly or with entropic regularization~\cite{cuturi_sinkhorn_2013}, to straighten the flow trajectories so that fewer solver steps are needed at sampling time~\cite{tong_improving_2024, pooladian_multisample_2023}.
For conditional generation, pairing across rows with different conditioning values mixes information across conditions and distorts the learned conditional distributions, and conditional OT counters this by adding a weighted conditioner distance to the transport cost~\cite{Kerrigan_2024, Chemseddine_2024, cheng_curse_2025}.

\paragraph{Mixture density networks and backbones.}
A Mixture Density Network predicts the weights, means, and covariances of a Gaussian mixture from the conditioning input~\cite{bishop_mixture_1994}, which gives an exact likelihood and sampling in a single forward pass.
Our backbone ablation tests gated linear units~\cite{dauphin_language_2017} with SwiGLU activations~\cite{shazeer_glu_2020}, adaptive layer normalization with zero-initialized residual gates (AdaLN-Zero) from Diffusion Transformers~\cite{peebles_scalable_2023}, and bottleneck residual blocks~\cite{he_deep_2016}.

\paragraph{Fast simulation in high-energy physics.}
Classical fast simulation replaces the \textsc{Geant4}~\cite{agostinelli_geant4_2003, allison_recent_2016} detector propagation with parametric smearing, as in \textsc{Delphes}~\cite{de_favereau_delphes_2014}, or with simplified detector geometry and shower parameterizations, as in CMS FastSim and its machine-learning refinement~\cite{abdullin_fast_2011, bein_refining_2024}, and it still requires parton showering and hadronization.
Generative surrogates have been widely explored to further accelerate collider simulation~\cite{adelmann_new_2022, butter_how_2019, paganini_calogan_2018, krause_calochallenge_2025}.
Among per-object jet surrogates, Musella and Pandolfi~\cite{musella_fast_2018} trained a conditional GAN on 7~TeV CMS Open Data simulation to generate reconstructed jet images from particle-level jets and the pileup.
Blue et al.~\cite{blue_conditional_2021} mapped post-shower parton jets to reconstructed jets with a conditional Wasserstein GAN without pileup, and Kronheim et al.~\cite{kronheim_implicit_2021} modeled generator-level to reconstructed-level jet kinematics with implicit quantile networks, later applying the same approach to emulate \textsc{Delphes}~\cite{kronheim_implicit_2024}.
CMS FlashSim~\cite{vaselli_flashsim_2024, vaselli_cms_2026} maps generator-level objects to reconstructed objects with per-object normalizing flows and flow matching, and Vaselli et al.~\cite{vaselli_endtoend_2024} compared discrete normalizing flows with flow matching in a toy detector and studied generator oversampling.
Parnassus~\cite{dreyer_parnassus_2024, dreyer_conditional_2025} maps truth-level particles to reconstructed particle-flow objects in public CMS full simulation, first for jets and then for entire events.
At the event level, Turbo-Sim and PIPPIN~\cite{quetant_turbo_2021, quetant_pippin_2024} map the hard-process partons of $t\bar{t}$ events to the reconstructed final state, and Howard et al.~\cite{howard_learning_2022} learn such a map from unpaired samples of $Z$-boson and top-quark decays.
For the matrix element method, Butter et al.~\cite{butter_two_2023} and Heimel et al.~\cite{heimel_precision_2024} learn conditional transfer densities from partons to reconstructed objects in $tHj$ production.
To our knowledge, apart from our companion study~\cite{dumbre_estimating_2026}, no published surrogate maps a single hard-process parton, with its flavor and the pileup, directly to its reconstructed jet in public CMS full simulation.

\paragraph{Scoring rules and the companion study.}
A sampler that ignores the conditioning and draws from the true marginal distribution is calibrated by construction, so calibration diagnostics alone cannot tell a sharp conditional forecast from an uninformative one~\cite{gneiting_probabilistic_2007}.
Strictly proper scoring rules such as the CRPS~\cite{Scoring_Rules_for_Continuous_Probability_Distributions, gneiting_strictly_2007, hersbach_decomposition_2000} reward calibration and sharpness together.
We estimate the CRPS from samples with the fair estimator of Ferro~\cite{ferro_fair_2014}, whose expected value does not depend on the number of samples.
Baattrup et al.~\cite{baattrup_pointwise_2026} combined per-event CRPS with marginal spectrum fidelity and coverage calibration on inverse problems in particle physics, and left open whether mixture heads can match flows on realistic multimodal problems.
For two-sample tests we use the Fr\'echet physics distance (FPD) of Kansal et al.~\cite{kansal_evaluating_2023} and neural classifier tests~\cite{lopez-paz_revisiting_2017, krause_fast_2023}.
Our companion study~\cite{dumbre_estimating_2026} introduced the dataset, the two baseline architectures, the \texttt{Marginal} and \texttt{LookupTable} reference samplers, and the CRPS skill score with the exact marginal floor.
None of its numerical results is reused here.
All runs are new trainings with a larger batch size ($16{,}384$ against $4{,}096$ there) and a higher learning rate ($6 \times 10^{-4}$ against $3 \times 10^{-4}$).
They use the same event splits, and we score them on the first 50,000 jets of each test split with 50 samples per jet, against the first 200,000 with 200 samples there.

\section{Task and Data}
\label{sec:data}

\subsection{Dataset}
\label{sec:dataset}

A hard-process quark ($u$, $d$, $s$, $c$, $b$) or gluon showers and hadronizes, and the detector response to the resulting particles is reconstructed as a jet.
We model the conditional density $p(y \mid c)$ of four residuals $y \in \mathbb{R}^4$ that describe the jet four-vector, given a conditioning vector $c \in \mathbb{R}^{26}$ with the parton's kinematics, flavor, and the pileup of the event (\texttt{Pileup\_nTrueInt}, the Poisson mean of the number of additional proton interactions per bunch crossing~\cite{cern_opendata_pileup_guide}).

We use CMS Open Data record 63168~\cite{cms_collaboration_qcd_pt-15to7000_tunecp5_flat2018_13tev_pythia8runiisummer20ul16nanoaodv9-106x_mcrun2_asymptotic_v17-v1nanoaodsim_2024}, a 2016 QCD simulation with $19{,}279{,}000$ events.
The events were generated at $\sqrt{s} = 13$~TeV with \textsc{Pythia}~8~\cite{sjostrand_introduction_2015} and Tune~CP5~\cite{the_cms_collaboration_extraction_2020}, with a flattened hard-scatter $\hat{p}_T$ spectrum (roughly uniform in $\ln\hat{p}_T$) between 15 and 7000~GeV, and passed through a full \textsc{Geant4}~\cite{agostinelli_geant4_2003, allison_recent_2016} detector simulation.
From each event we take the two outgoing hard-process partons with the highest $p_T$ and the reconstructed anti-$k_T$~\cite{cacciari_antikt_2008} jets with $R = 0.4$ and $|\eta^{\mathrm{jet}}| < 2.4$ that pass the tight jet identification.
A parton and a jet form a pair when each is the other's nearest neighbor in $\Delta R = \sqrt{\Delta\eta^2 + \Delta\phi^2}$ and $\Delta R < 0.2$, so each parton matches at most one jet and each jet at most one parton.
Appendix~\ref{app:data} gives the full selection.

We train and evaluate on $50 \le p_T^{\mathrm{parton}} < 1000$~GeV, which leaves $10{,}762{,}714$ pairs in $7{,}125{,}749$ events with one or two matched jets each.
The sample is generated with a flattened $\hat{p}_T$ spectrum and we do not use its generator weights, so every pair has unit weight.
The flavor mix is therefore that of the unweighted sample, with 56.2\% gluons, 39.0\% light quarks ($uds$), 2.9\% $c$ and 1.9\% $b$.
The same dataset was used in our companion study~\cite{dumbre_estimating_2026}.

\subsection{Conditioner, Targets, and Splits}
\label{sec:features}

The conditioning vector combines four blocks.
The first has three kinematic features of the parton, $\ln p_T^{\mathrm{parton}}$, $|\eta^{\mathrm{parton}}|$ and $\ln\cosh\eta^{\mathrm{parton}}$.
The second is the event pileup, \texttt{Pileup\_nTrueInt}.
The third is a six-dimensional one-hot encoding of the parton flavor ($d$, $u$, $s$, $c$, $b$, $g$), in which quarks and antiquarks share one entry.
The fourth has 16 azimuthal Fourier features, $\sin(k\phi^{\mathrm{parton}})$ and $\cos(k\phi^{\mathrm{parton}})$ for $k = 1, \dots, 8$, which let the network pick up $\phi$ modulations of the detector response.
The three kinematic features and the pileup are $z$-scored with the training split.
The flavor one-hot and the Fourier features, which already lie between $-1$ and $1$, are used as they are.

Both surrogates predict four residuals of the jet relative to its parton,
\begin{align}
    y_0 &= \ln\!\left(\frac{p_T^{\mathrm{jet}}}{p_T^{\mathrm{parton}}}\right), \label{eq:y0} \\
    y_1 &= \mathrm{sign}(\eta^{\mathrm{parton}})\,\bigl(\eta^{\mathrm{jet}} - \eta^{\mathrm{parton}}\bigr), \label{eq:y1} \\
    y_2 &= \mathrm{atan2}\!\bigl(\sin(\phi^{\mathrm{jet}} - \phi^{\mathrm{parton}}),\, \cos(\phi^{\mathrm{jet}} - \phi^{\mathrm{parton}})\bigr), \label{eq:y2} \\
    y_3 &= \ln\!\left(\frac{m_{\mathrm{jet}}}{p_T^{\mathrm{jet}}}\right). \label{eq:y3}
\end{align}
For a parton at exactly $\eta^{\mathrm{parton}} = 0$ we take the sign in $y_1$ to be $+1$, so that $y_1$ keeps the $\eta$ shift instead of being set to zero.
The factor $\mathrm{sign}(\eta^{\mathrm{parton}})$ folds the two hemispheres together, so a shift toward larger $|\eta|$ is positive on both sides of the detector.
The targets are not standardized.
To map sampled residuals back to a jet four-momentum, we first clamp any sample outside the matching disk ($\sqrt{y_1^2 + y_2^2} > 0.2$) radially onto the $\Delta R = 0.2$ boundary, and then invert Eqs.~\eqref{eq:y0} to~\eqref{eq:y3}.
The fraction of samples that fall outside this disk before clamping is one of the diagnostics we report.

We split the data by event.
For each random seed $s \in \{1, 2, 3\}$, the events are divided into 80\% training, 10\% validation and 10\% test sets, so both jets of a two-jet event land in the same split.
The split depends on the seed, so each seed has its own test set of about $1.08 \times 10^{6}$ jets.

\subsection{Conditional Skill and Reference Samplers}
\label{sec:target_tour}

\begin{figure*}[tp]
\includegraphics[width=\textwidth]{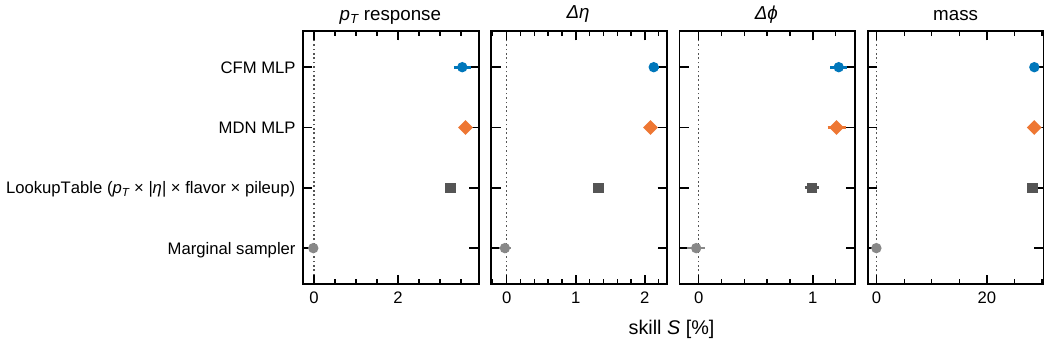}
\caption{\label{fig:skill_ladder}Conditional skill $S = 1 - \crpsratio$ per target, in percent, for the \texttt{Marginal} sampler, the \texttt{LookupTable} ($p_T \times |\eta| \times$ flavor $\times$ pileup), the MDN MLP and the CFM MLP. $S = 0$ means no information beyond the marginal. Markers show the mean over three seeds and bars the standard deviation over the seeds.}
\end{figure*}

Following our companion study~\cite{dumbre_estimating_2026}, we score a predictor on each target by the Continuous Ranked Probability Skill Score (CRPSS),
\begin{equation}
    S = 1 - \frac{\mathrm{CRPS}}{\mathrm{CRPS}_{\mathrm{floor}}},
    \label{eq:crpss}
\end{equation}
where $\mathrm{CRPS}_{\mathrm{floor}}$ is the CRPS of a forecast that knows only the global marginal distribution of that target over the test spectrum.
A skill $S = 0$ means no information beyond the marginal, and $S = 1$ would be a perfect deterministic forecast.
We call $S$ the conditional skill and quote it in percent.
Differences in $S$ are given as plain numbers, mostly in units of $10^{-3}$, which is 0.1 percentage points.
Figure~\ref{fig:skill_ladder} shows it for four predictors.
The \texttt{Marginal} sampler ignores the conditioning and sits at $S = 0$ within seed noise.
The \texttt{LookupTable} is a binned conditional sampler over $40 \times 12 \times 6$ quantile bins in $p_T^{\mathrm{parton}}$, $|\eta^{\mathrm{parton}}|$ and pileup for each of the six flavors, with a fallback for cells with fewer than 20 training jets.
The other two are the surrogates.
The skill that the CFM reaches is large for the mass fraction $y_3$ ($28.6\%$), modest for the $p_T$ response $y_0$ ($3.5\%$) and for $\Delta\eta$ ($2.1\%$), and smallest for $\Delta\phi$ ($1.2\%$).
These small values are consistent with a large spread from showering, hadronization and detector response at fixed parton kinematics.
Both learned models reach a higher $S$ than the \texttt{LookupTable} on all four targets and in every seed.
For the CFM the margins are resolved with three seeds on $\Delta\eta$ and on the mass fraction, and for the MDN also on the $p_T$ response.
Still, the \texttt{LookupTable} recovers 99\% of the CFM's skill on the mass fraction, 92\% on the $p_T$ response, 81\% on $\Delta\phi$ and 63\% on $\Delta\eta$.

\begin{figure*}[tp]
\includegraphics[width=\textwidth]{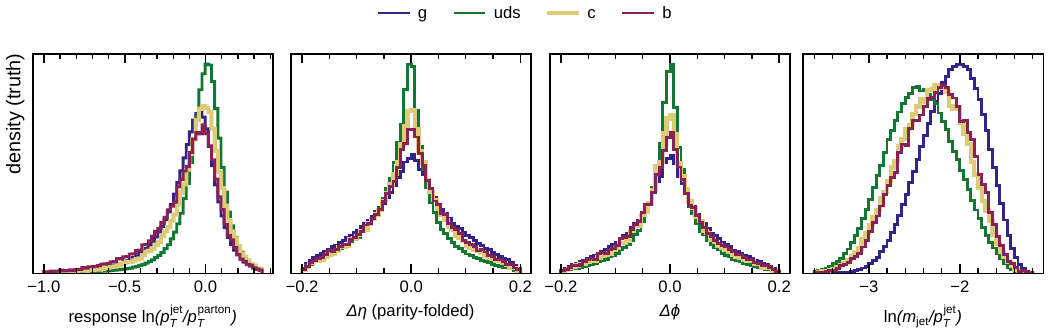}
\caption{\label{fig:targets_by_flavour}Truth distributions of the four targets $y_0, \dots, y_3$ for each flavor.}
\end{figure*}

The two main targets follow different parts of the conditioning (Fig.~\ref{fig:targets_by_flavour}).
As in the CMS jet energy calibration~\cite{khachatryan2017jet}, flavor separates the $p_T$ response.
In a fiducial window with $90 \le p_T^{\mathrm{parton}} \le 110$~GeV, $|\eta^{\mathrm{parton}}| < 2.4$ and generator $\hat{p}_T$ between 80 and 170~GeV, the mean log response of gluon jets is lower than that of light-quark jets by $(115.6 \pm 1.4) \times 10^{-3}$, where $\pm$ is the standard deviation over the three test splits.
The mass fraction changes most with $p_T^{\mathrm{parton}}$.
For $|\eta| < 1$, the mean $m_{\mathrm{jet}}/p_T^{\mathrm{jet}}$ of $uds$ jets falls from $0.137$ at $50 \le p_T^{\mathrm{parton}} < 95$~GeV to $0.080$ at $180.5 \le p_T^{\mathrm{parton}} < 1000$~GeV.
At fixed $p_T^{\mathrm{parton}}$, gluon jets carry more mass than light-quark jets, with $\langle m/p_T \rangle_g / \langle m/p_T \rangle_{uds} = 1.240 \pm 0.003$ in the fiducial window.
The response is also skewed, with a long tail toward low values, and $\Delta\eta$ and $\Delta\phi$ are sharply peaked at zero and end at the edge of the matching disk.
The split between flavor and $p_T^{\mathrm{parton}}$ returns in the coupling ablation of Sec.~\ref{sec:couplings}.

\section{Models and Training}
\label{sec:models}

\subsection{Conditional Flow Matching}
\label{sec:cfm_models}

The CFM surrogate~\cite{lipman_flow_2023} learns a time-dependent velocity field $v_\theta(x_t, t, c)$ that transports samples from a base prior $x_0$ at $t = 0$ to the target jet residuals $x_1 = y$ at $t = 1$.
We use a linear interpolation path with $\sigma_{\min} = 0$,
\begin{equation}
    x_t = (1 - t)\,x_0 + t\,x_1, \qquad t \sim \mathcal{U}(0, 1),
    \label{eq:cfm_path}
\end{equation}
and train the network by minimizing the mean-squared error between $v_\theta(x_t, t, c)$ and the target velocity $x_1 - x_0$.
The base prior is a diagonal Gaussian whose mean and standard deviation match the training split of each target.
A sample is drawn by integrating the ordinary differential equation
\begin{equation}
    \frac{dx_t}{dt} = v_\theta(x_t, t, c)
    \label{eq:cfm_ode}
\end{equation}
from a draw $x_0$ of the base prior at $t = 0$ to $t = 1$ with the explicit midpoint solver.
With $N$ steps of size $h = 1/N$, the state $x_k$ at $t_k = kh$ is advanced by
\begin{equation}
    x_{k+1} = x_k + h\, v_\theta\!\left(x_k + \tfrac{h}{2}\, v_\theta(x_k, t_k, c),\; t_k + \tfrac{h}{2},\; c\right),
    \label{eq:midpoint}
\end{equation}
which takes two network evaluations per step, and we use $N = 100$ unless stated otherwise.
The noise $x_0$ is drawn independently for each training row, which we call independent pairing, and Sec.~\ref{sec:couplings} tests the alternatives.

\begin{figure*}[tp]
\centering
\resizebox{0.485\textwidth}{!}{%
\begin{tikzpicture}[baseline=(current bounding box.north),x=1mm,y=1mm,arr/.style={-{Stealth[length=1.5mm]}, semithick},
  lab/.style={font=\footnotesize, align=left}]
\slab{0}{96}{15}{12}{inputgrey}{$x_t$ (4)}
\slab{19}{104}{43}{8}{inputgrey}{$t$ $\to$ 64 sin/cos\\frequencies (128)}
\draw[arr] (40.5,104) -- (40.5,100.5);
\slab{19}{91}{43}{8.5}{inputgrey}{Linear 128 $\to$ 128, SiLU\\Linear 128 $\to$ 128}
\slab{66}{92}{18}{16}{inputgrey}{$c$ (26)}
\draw[arr] (7.5,96) -- (7.5,87);
\draw[arr] (40.5,91) -- (40.5,87);
\draw[arr] (75,92) -- (75,87);
\slab{0}{79}{84}{7}{inputgrey}{concatenation (158)}
\draw[arr] (42,79) -- (42,73);
\slab{12}{63}{60}{9}{cfmblue}{Linear 158 $\to$ 512, SiLU}
\draw[arr] (42,63) -- (42,58);
\slab{12}{45}{60}{12}{cfmblue}{5 $\times$ [Linear 512 $\to$ 512, SiLU]}
\draw[decorate,decoration={brace,amplitude=2.2mm,mirror},line width=0.4pt] (77,45) -- (77,72)
  node[midway,right=2.6mm,lab] {6 hidden\\layers,\\width 512};
\draw[arr] (42,45) -- (42,40);
\slab{12}{31}{60}{8}{cfmblue}{Linear 512 $\to$ 4, zero-initialized}
\draw[arr] (42,31) -- (42,26);
\node[font=\footnotesize, draw, rounded corners=2pt, inner sep=3pt, fill=cfmblue!10] at (42,21) {velocity $v_\theta(x_t,t,c) \in \mathbb{R}^4$};
\node[font=\small\bfseries] at (42,118) {(a) CFM velocity network};
\end{tikzpicture}}\hfill
\resizebox{0.485\textwidth}{!}{%
\begin{tikzpicture}[baseline=(current bounding box.north),x=1mm,y=1mm,arr/.style={-{Stealth[length=1.5mm]}, semithick},
  lab/.style={font=\footnotesize, align=left}]
\slab{25}{99}{34}{9}{inputgrey}{conditioner $c$ (26)}
\draw[arr] (42,99) -- (42,94);
\slab{12}{83}{60}{10}{mdnorange}{Linear 26 $\to$ 512, SiLU}
\draw[arr] (42,83) -- (42,78);
\slab{12}{65}{60}{12}{mdnorange}{5 $\times$ [Linear 512 $\to$ 512, SiLU]}
\draw[decorate,decoration={brace,amplitude=2.2mm,mirror},line width=0.4pt] (77,65) -- (77,93)
  node[midway,right=2.6mm,lab] {6 hidden\\layers,\\width 512};
\draw[arr] (42,65) -- (42,60);
\slab{12}{52}{60}{7}{mdnorange}{LayerNorm (affine)}
\draw[arr] (22,52) -- (14,46); \draw[arr] (42,52) -- (42,46); \draw[arr] (62,52) -- (70,46);
\slab{0}{29}{28}{16}{mdnorange}{3-layer SiLU head\\width 256\\output 8}
\slab{29}{29}{28}{16}{mdnorange}{3-layer SiLU head\\width 256\\output 32}
\slab{58}{29}{28}{16}{mdnorange}{3-layer SiLU head\\width 256\\output 80}
\draw[arr] (14,29) -- (14,24); \draw[arr] (43,29) -- (43,24); \draw[arr] (72,29) -- (72,24);
\node[font=\footnotesize, align=center] at (14,19) {mixture logits\\$\pi_k$ ($K = 8$)};
\node[font=\footnotesize, align=center] at (43,19) {means $\mu_k$\\($4K$)};
\node[font=\footnotesize, align=center] at (72,19) {Cholesky entries\\of $L_k$ ($10K$)};
\draw[arr] (14,13) -- (14,9); \draw[arr] (43,13) -- (43,9); \draw[arr] (72,13) -- (72,9);
\node[font=\footnotesize, draw, rounded corners=2pt, inner sep=3pt, fill=mdnorange!10, text width=82mm, align=center] at (43,5) {$p(y\,|\,c) = \sum_k \pi_k\, \mathcal{N}(y;\, \mu_k, L_k L_k^{\top})$};
\node[font=\small\bfseries] at (42,116) {(b) MDN};
\end{tikzpicture}}
\caption{\label{fig:architectures}The baseline networks of the two families. (a) The CFM velocity network. The time $t$ is embedded with 64 sinusoidal frequencies and a two-layer MLP and concatenated with the noisy state $x_t$ and the conditioner $c$. The output layer is initialized to zero, so the untrained network predicts zero velocity. (b) The MDN maps the conditioner through the same six hidden layers and a LayerNorm into three heads, one for each set of mixture parameters. The three heads are the logits of the $K = 8$ component weights, the $4K$ means and the $10K$ entries of the Cholesky factors.}
\end{figure*}
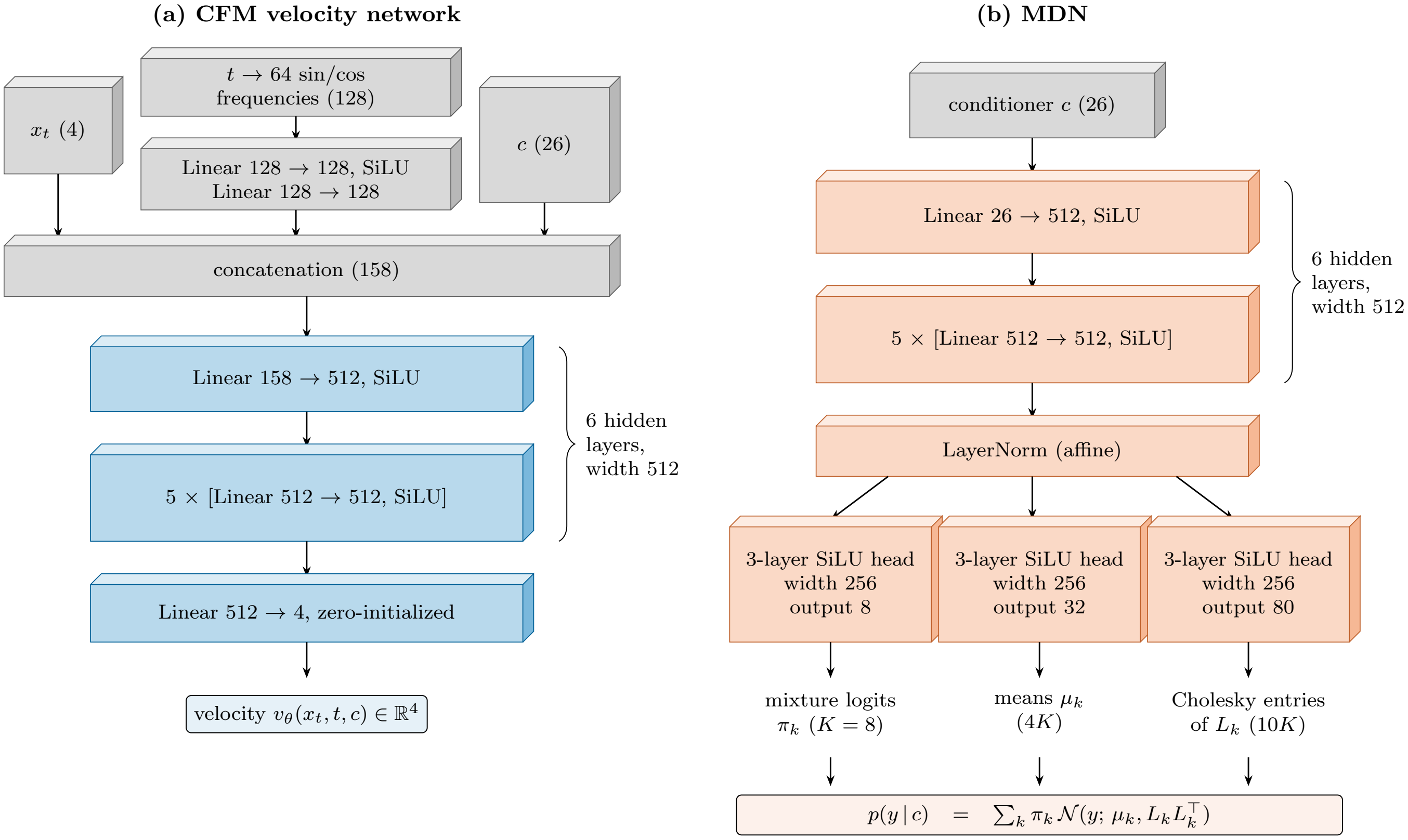

The baseline CFM MLP has $1{,}429{,}764$ parameters (Fig.~\ref{fig:architectures}(a)).
The time $t$ is encoded with 64 sinusoidal frequencies and a two-layer SiLU MLP, concatenated with the noisy state $x_t$ and the conditioning vector $c$ into a 158-dimensional input, and passed through six Linear+SiLU hidden layers of width 512 and a zero-initialized linear output head.

\subsection{Mixture Density Network}
\label{sec:mdn_models}

The MDN surrogate~\cite{bishop_mixture_1994} models $p(y \mid c)$ directly as a mixture of $K = 8$ four-dimensional Gaussians with full covariance matrices~\cite{williams_using_1996},
\begin{equation}
    p_\theta(y \mid c) = \sum_{k=1}^{K} \pi_k(c)\,\mathcal{N}\!\bigl(y;\, \mu_k(c),\, \Sigma_k(c)\bigr),
    \label{eq:mdn_density}
\end{equation}
where $\Sigma_k = L_k L_k^\top$ is parameterized by a lower-triangular Cholesky factor $L_k$.
Sampling takes a single forward pass.
A component index $k$ is drawn from the weights $\pi_k(c)$ with the Gumbel-max trick~\cite{maddison2014sampling}, which picks the $k$ with the largest $\ln \pi_k(c) + g_k$ for independent standard Gumbel draws $g_k$, and a sample is formed as $y = \mu_k(c) + L_k(c)\,\epsilon$ with $\epsilon \sim \mathcal{N}(0, I_4)$.
The training loss adds a variance-calibration penalty to the exact negative log-likelihood (NLL),
\begin{equation}
    \mathcal{L}_{\mathrm{MDN}} = -\frac{1}{B}\sum_{i=1}^{B} \ln p_\theta(y_i \mid c_i) + \lambda_{\mathrm{calib}}\bigl(\overline{d^2} - 4\bigr)^2,
    \label{eq:mdn_loss}
\end{equation}
with $\lambda_{\mathrm{calib}} = 0.1$.
Here $\overline{d^2}$ is the batch mean of the squared residual of each jet from the mixture mean, in units of the mixture variance of each target and summed over the four targets,
\begin{equation}
    d^2 = \sum_{j=0}^{3} \frac{(y_j - \bar{\mu}_j)^2}{\bar{\sigma}_j^2},
    \label{eq:mdn_d2}
\end{equation}
where $\bar{\mu} = \sum_k \pi_k \mu_k$ is the mixture mean and
\begin{equation}
    \bar{\sigma}_j^2 = \sum_{k=1}^{K} \pi_k \left[ (\Sigma_k)_{jj} + (\mu_{k,j} - \bar{\mu}_j)^2 \right]
    \label{eq:mdn_var}
\end{equation}
is the mixture variance of target $j$, by the law of total variance.
To prevent early component collapse, the mixture-weight logits are divided by a temperature that is annealed from $1.5$ to $1.0$ over the first 50 epochs.
None of the eight components collapses.
On the first 10,000 test jets the smallest mean weight of a component is 0.019 to 0.021 across the seeds, and the effective number of components, $\exp(-\sum_k \pi_k \ln \pi_k)$ averaged over jets, is 5.1 to 5.7.

The baseline MDN MLP has $1{,}950{,}328$ parameters (Fig.~\ref{fig:architectures}(b)).
It maps the conditioner through six Linear+SiLU layers of width 512 and a LayerNorm into three three-layer heads of hidden width $w/2 = 256$ that output the $K$ mixture logits, the $4K$ mean components, and the $10K$ Cholesky entries.
Because of these heads the MDN has about $36\%$ more parameters than the CFM.
Parameter counts are matched within each family in the backbone ablation, not across families.

\subsection{Training Recipe and Compute}
\label{sec:training_recipe}

Every model is trained with the same recipe (Table~\ref{tab:recipe}).
We use AdamW~\cite{Loshchilov2017DecoupledWD} with a peak learning rate of $6 \times 10^{-4}$, weight decay $10^{-5}$, batch size $16{,}384$ and 100 epochs ($52{,}500$ steps), with a linear warmup over the first $2{,}000$ steps, a cosine decay~\cite{Loshchilov2016SGDRSG} to zero and gradient clipping at a global norm of $1.0$.
No variant was tuned.
Each run keeps the checkpoint from the epoch with the lowest validation loss.
For the CFM runs that trained, this epoch lies between $93$ and $100$.
For the MDN runs it lies between $30$ and $45$, so the MDN checkpoints are in effect early-stopped.
On a single NVIDIA RTX 5060 Ti GPU (16~GB), the 100 epochs take $23.4 \pm 0.1$~minutes per seed for the CFM MLP and $21.1 \pm 0.1$~minutes for the MDN MLP, including each epoch's validation pass and validation CRPS probe.
All 48 runs of the study took $48.1$~GPU-hours including their end-of-training evaluation.

\section{The Surrogates: CFM vs.\ MDN}
\label{sec:core}

This section compares the two surrogates, the CFM MLP with independent pairing and the MDN MLP.
Every number is a mean over the three seeds, with the standard deviation over seeds after the $\pm$ sign.
Each seed has its own test split, so differences between the families are paired by seed.
With three seeds a paired difference has two degrees of freedom, and we call it resolved when $|t| > 4.30$.
Otherwise we write that the difference is not resolved with three seeds.
Because about forty comparisons are tested in this section without a multiplicity correction, we focus on consistent trends across metrics rather than isolated rows.

Distances to truth are compared with a truth-vs-truth noise floor.
For each seed we pool the test and validation truth, split it by event into two halves, and compute the same statistic between the halves.
The floor is the mean over five random splits per seed.
A model at the floor cannot be told from truth by that statistic, which is weaker than saying it is exact.
For statistics driven by the parton spectrum the floor is an upper estimate, because the two halves come from different events and so differ in their partons, while a model is compared with truth on the same partons.
CRPS uses 50 samples for each of the first 50,000 test jets, and the jet-physics tests use one sample for each of the roughly $1.08 \times 10^{6}$ test jets of a seed.
Appendix~\ref{app:tables} defines the estimators.

\subsection{Sampling Speed}
\label{sec:cost}

\begin{figure*}[tp]
\includegraphics[width=0.9\textwidth]{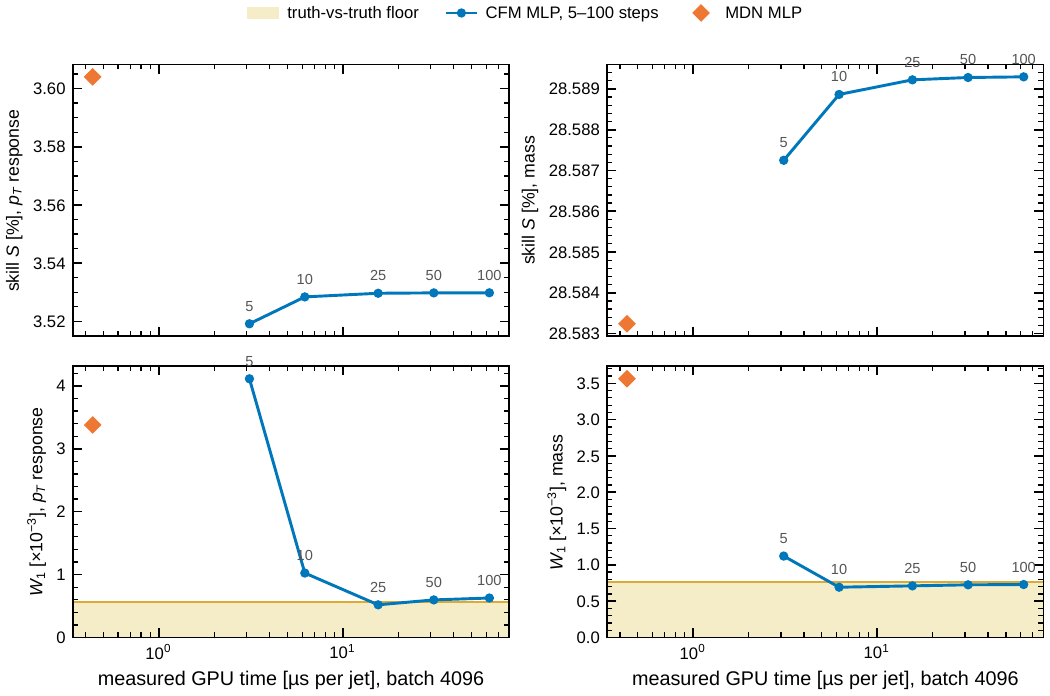}
\caption{\label{fig:cost_vs_quality}Quality against cost. The CFM MLP at 5, 10, 25, 50 and 100 midpoint steps against the measured GPU time per jet at batch size 4096, and the MDN MLP as a single point. Top: skill $S$ of the $p_T$ response (left) and of the mass fraction (right), in percent. Bottom: $W_1$ of the same two targets in units of $10^{-3}$, with the truth-vs-truth floor as the yellow band. The vertical ranges of the skill panels are less than 0.1 percentage points wide. Points are means over three seeds.}
\end{figure*}

Speed is the reason to use a surrogate, and it is where the two families differ most.
On one NVIDIA RTX 5060 Ti at batch size 4096, the MDN needs $0.437~\mu$s per jet, or about 2.3 million jets per second.
The CFM needs $62.4~\mu$s at 100 midpoint steps, $15.52~\mu$s at 25 steps and $3.10~\mu$s at 5 steps.
That is $143\times$, $36\times$ and $7\times$ the MDN, or about 16,000, 64,000 and 320,000 jets per second.
At 5 steps, however, the CFM has not converged, and its $p_T$ response is no closer to truth than that of the MDN (Fig.~\ref{fig:cost_vs_quality}).
The time of the CFM grows linearly with the number of steps.
Neither model depends much on the batch size.
From 1,024 to 65,536 jets per batch, the CFM takes $62$ to $69~\mu$s per jet at 100 steps and the MDN $0.44$ to $0.56~\mu$s, and both are fastest at 4,096.
These times cover only the noise draw and the network, with the conditioner already on the GPU, and each is the median of 20 timed calls after 5 warm-up calls with the seed-1 checkpoints.
A full run also builds the conditioner and turns the samples into jets.
Building the conditioner from the parton arrays on the CPU and copying it to the GPU takes $0.28~\mu$s per jet, and reconstructing the jet four-vectors on the GPU and copying them back takes $0.04~\mu$s.
These steps do not depend on the model.
They add about 2\% to the CFM at 25 steps, but they raise the time of the MDN by about three quarters, to about $0.76~\mu$s per jet or 1.3 million jets per second.
We have no timing of the conventional simulation chain on the same hardware, so we report only the absolute times of the surrogates.

Fewer solver steps buy speed at some cost in the marginals (Fig.~\ref{fig:cost_vs_quality}).
The skill of the CFM hardly moves with the number of steps, from $S = 3.519\%$ at 5 steps to $3.530\%$ at 100 for the $p_T$ response.
Its Wasserstein-1 distance to truth ($W_1$) does move.
For the $p_T$ response it is $(4.11 \pm 0.28) \times 10^{-3}$ at 5 steps, $(1.02 \pm 0.36) \times 10^{-3}$ at 10 steps and $(0.63 \pm 0.15) \times 10^{-3}$ at 100 steps, and from 25 steps on it stays near $0.6 \times 10^{-3}$.
Under the convergence rule of Sec.~\ref{sec:cpl_steps} the CFM is converged at 25 steps, a quarter of the time.
The MDN is faster than the CFM at every step count.

A surrogate can also draw several jets for each parton, but the draws share their parton, so they add less than independent jets where the parton fixes the observable.
We test this with 50 draws per parton and the spread of each histogram bin over ten disjoint groups of 5,000 test partons.
For the $p_T$ response of the CFM this spread matches the uncertainty expected if all draws were independent ($0.97 \pm 0.11$ times it, as a median over the bins), while for the jet $p_T$ and $\eta$, which the parton kinematics dominate, it is $2.4 \pm 0.1$ and $4.2 \pm 0.1$ times as large.
The fold-aware bin uncertainties of Vaselli et al.~\cite{vaselli_endtoend_2024}, which count each parton as one unit, cover the spread in all three cases and are conservative for the response, where the spread is $0.64 \pm 0.06$ of their estimate.

\subsection{Skill, Marginals, and Calibration}
\label{sec:skill}

Table~\ref{tab:families} lists the scores of the two surrogates.
They tie in conditional skill.
The paired differences in $S$, MDN minus CFM, are below $10^{-3}$ on all four targets, and none is resolved ($|t| \le 1.3$).
The tie is tight for the mass fraction, where the half-width of the 95\% confidence interval of the difference is 0.4\% of the CFM's skill.
It is loose for the $p_T$ response, where the half-width is 10.8\% of the skill, because that skill is only 3.5\% to begin with.

\begin{table*}[tp]
\caption{\label{tab:families}MDN MLP and CFM MLP on the test splits, as the mean $\pm$ the standard deviation over three seeds. Higher is better for $S$ and lower in the other rows, except that an AUC of 0.5 means the classifier cannot tell the model from truth. The difference column is MDN $-$ CFM, as the mean $\pm$ the standard deviation of the same-seed differences, with the paired $t$ in parentheses and $^{*}$ marking $|t| > 4.30$. It is in the units of the row, except for the $S$ and AUC rows, which are in units of $10^{-3}$, and for AUC it is the difference of $|\mathrm{AUC} - 0.5|$. CI/skill is the 95\% confidence half-width of the difference as a share of the CFM's skill $S$. The $S$ rows use the first 50,000 test jets with 50 samples each and the global floor. The HDR rows use 20,000 jets with 20 samples for both models, with an ODE density at 50 steps for the CFM and the exact density for the MDN. The GPU time is per jet at batch size 4096 with the seed-1 checkpoints, at 100 midpoint steps for the CFM, and the training time is the sum over the 100 epochs, including the validation passes. The log-likelihood is left out because it cannot be compared between the families.}
\begin{ruledtabular}
\begin{tabular}{lrrrr}
Metric & CFM MLP & MDN MLP & Difference MDN $-$ CFM ($t$) & CI/skill \\
\hline
$S$, $p_T$ response [\%] & $3.53 \pm 0.20$ & $3.60 \pm 0.09$ & $+0.74 \pm 1.54$ ($+0.8$) & 10.8\% \\
$S$, $\Delta\eta$ [\%] & $2.13 \pm 0.08$ & $2.08 \pm 0.05$ & $-0.47 \pm 1.19$ ($-0.7$) & 13.8\% \\
$S$, $\Delta\phi$ [\%] & $1.23 \pm 0.07$ & $1.21 \pm 0.08$ & $-0.19 \pm 0.25$ ($-1.3$) & 5.0\% \\
$S$, mass [\%] & $28.59 \pm 0.21$ & $28.58 \pm 0.22$ & $-0.06 \pm 0.42$ ($-0.3$) & 0.4\% \\
$W_1$, $p_T$ response [$10^{-3}$] & $0.63 \pm 0.15$ & $3.38 \pm 0.72$ & $+2.75 \pm 0.60$ ($+8.0^{*}$) & n/a \\
$W_1$, mass [$10^{-3}$] & $0.73 \pm 0.15$ & $3.56 \pm 1.05$ & $+2.83 \pm 1.08$ ($+4.6^{*}$) & n/a \\
KL divergence, mass [$10^{-3}$] & $0.32 \pm 0.04$ & $1.21 \pm 0.04$ & $+0.89 \pm 0.01$ ($+133.4^{*}$) & n/a \\
FPD, targets and conditioning [$10^{-6}$] & $0.4 \pm 0.6$ & $6.5 \pm 3.8$ & $+6.1 \pm 3.2$ ($+3.4$) & n/a \\
AUC, targets & $0.501 \pm 0.002$ & $0.549 \pm 0.000$ & $+47.54 \pm 1.54$ ($+53.6^{*}$) & n/a \\
AUC, targets and conditioning & $0.501 \pm 0.002$ & $0.533 \pm 0.019$ & $+31.68 \pm 18.39$ ($+3.0$) & n/a \\
HDR maximum deviation [$10^{-2}$] & $0.48 \pm 0.16$ & $0.87 \pm 0.28$ & $+0.39 \pm 0.28$ ($+2.4$) & n/a \\
HDR rank KS distance [$10^{-2}$] & $0.58 \pm 0.16$ & $0.97 \pm 0.24$ & $+0.39 \pm 0.27$ ($+2.5$) & n/a \\
GPU time per jet [$\mu$s] & 62.40 & 0.437 & $\times 143$ (CFM/MDN) & n/a \\
Training time [min] & $23.4 \pm 0.1$ & $21.1 \pm 0.1$ & $\times 0.90$ (MDN/CFM) & n/a \\
\end{tabular}
\end{ruledtabular}
\end{table*}

\begin{figure*}[tp]
\includegraphics[width=\textwidth]{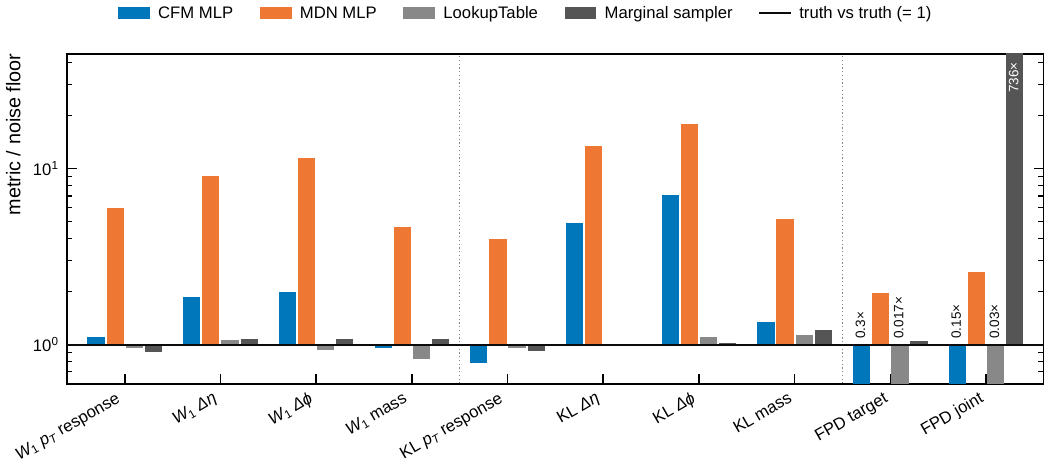}
\caption{\label{fig:floor_units}$W_1$, binned KL divergence and Fr\'echet physics distance (FPD) of the CFM MLP, the MDN MLP, the \texttt{LookupTable} and the \texttt{Marginal} sampler in units of the truth-vs-truth noise floor, for each target. The line at 1 marks a statistic that cannot be told from truth. Bars show the mean over three seeds, and a bar cut by the axis carries its value. The FPD is extrapolated to an infinite sample, and between two halves of the truth it is zero in 6 of the 15 splits on the targets together with the conditioning variables, $(2.5 \pm 3.4) \times 10^{-6}$ on average, so the FPD ratios of the models scatter widely. Only the \texttt{Marginal} sampler is far above that floor, at $736\times$.}
\end{figure*}

The marginal distributions separate the two models (Fig.~\ref{fig:floor_units}).
In units of the noise floor, the $W_1$ of the CFM sits at $1.1\times$ and $1.0\times$ the floor on the $p_T$ response and the mass fraction, and that of the MDN at $6.0\times$ and $4.7\times$ ($t = +8.0$ and $+4.6$ for the differences).
On the two angular targets neither model reaches the floor.
The CFM is at $1.9\times$ ($\Delta\eta$) and $2.0\times$ ($\Delta\phi$), and the MDN at $9.1\times$ and $11.5\times$.
A classifier two-sample test on the four targets separates the MDN from truth (area under the ROC curve $0.549$, where $0.5$ is chance) but not the CFM ($0.501 \pm 0.002$).
In seed 2 the classifier that also sees the conditioning scores only $0.511$ on the MDN, below the target-only classifier ($0.549$), and this lowers the $t$ of that row of Table~\ref{tab:families}.
This is consistent with a training artifact of the classifier, but we do not test this.
On this task a mixture head therefore matches a flow in per-jet CRPS skill while falling behind on the one-dimensional marginals.
This is one data point, from a forward-simulation task, on the question that Baattrup et al.~\cite{baattrup_pointwise_2026} leave open.
A finite mixture of Gaussians is a natural suspect for the sharp peaks and heavy tails of these targets (Fig.~\ref{fig:targets_by_flavour}), but we have not tested this.

Both models keep the flavor dependence of Sec.~\ref{sec:target_tour}.
In the fiducial window, truth has a gluon minus $uds$ mean response of $(-115.6 \pm 1.4) \times 10^{-3}$.
The CFM gives $(-114.6 \pm 2.0) \times 10^{-3}$ and the MDN $(-111.5 \pm 1.8) \times 10^{-3}$, and the ratio of the mean mass fractions of gluon to $uds$ jets is $1.238 \pm 0.003$ and $1.235 \pm 0.009$ against $1.240 \pm 0.003$ in truth.

\begin{figure}[tp]
\includegraphics[width=\columnwidth]{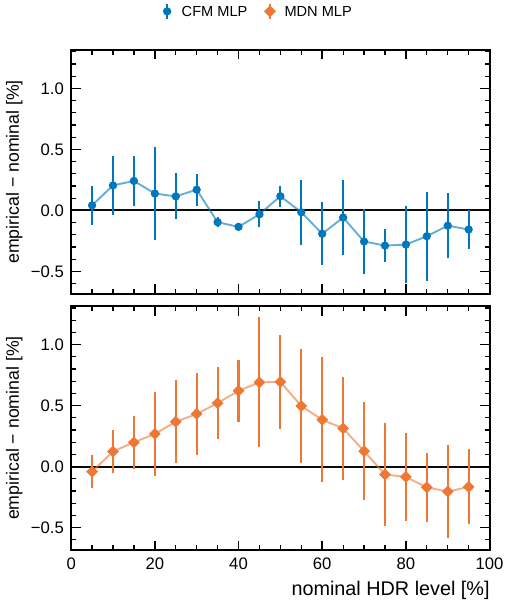}
\caption{\label{fig:hdr}Coverage of highest-density regions of the joint four-dimensional density, empirical minus nominal, against the nominal level, for the CFM MLP (top) and the MDN MLP (bottom). Both use the first 20,000 test jets with 20 samples each, with an ODE density at 50 steps for the CFM and the exact density for the MDN. Markers show the mean over three seeds and bars the standard deviation over seeds, and zero means calibrated.}
\end{figure}

Both are also close to calibrated.
For the coverage of highest-density regions (HDR)~\cite{hanley_ensemble_2013} of the joint four-dimensional density (Fig.~\ref{fig:hdr}), the maximum deviation between empirical and nominal coverage is $(0.48 \pm 0.16)\%$ for the CFM and $(0.87 \pm 0.28)\%$ for the MDN at the same evaluation size ($t = +2.4$, not resolved).
The CFM stays within $0.3\%$ of nominal at every level, and the MDN covers the truth slightly too often at the middle levels, by up to $0.7\%$ at 50\%.
Inside cells of $p_T^{\mathrm{parton}}$ and flavor, the calibration statistic of Sec.~\ref{sec:cpl_metrics} is $0.83 \pm 0.03$ for the CFM and $0.90 \pm 0.03$ for the MDN on the mass fraction, against a floor of $0.87 \pm 0.04$.
Both are near the floor, and the MDN is slightly but resolvably less calibrated than the CFM within cells ($t = +18.1$).

\subsection{Support and Joint Shape}
\label{sec:support}

\begin{figure*}[tp]
\includegraphics[width=0.9\textwidth]{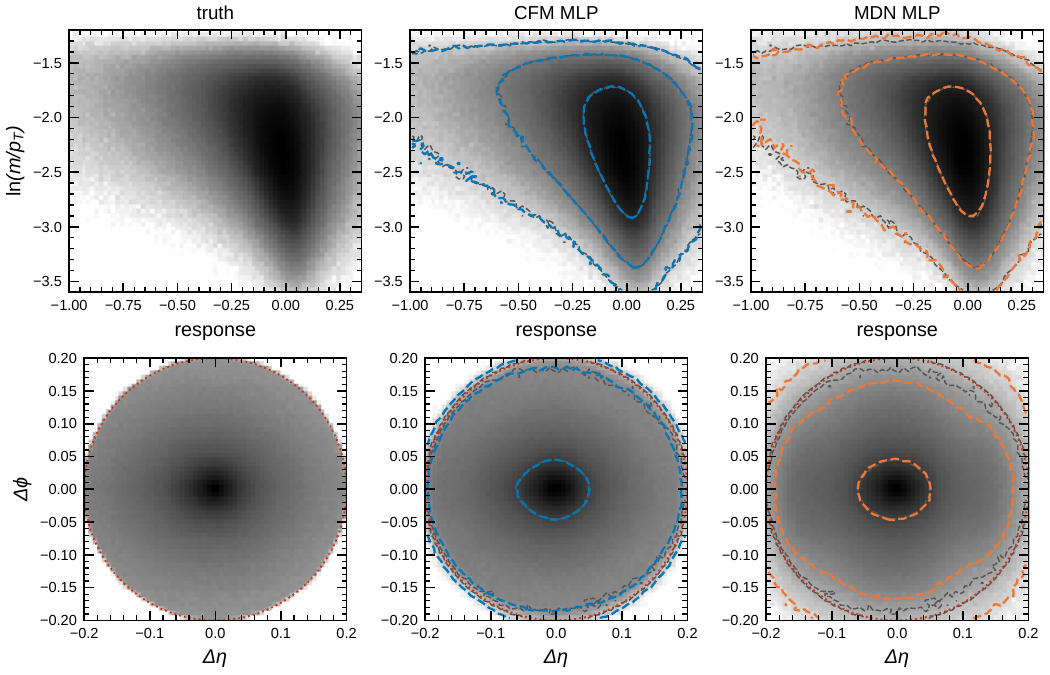}
\caption{\label{fig:joint_shapes}Joint densities of the response and $\ln(m_{\mathrm{jet}}/p_T^{\mathrm{jet}})$ (top) and of $(\Delta\eta, \Delta\phi)$ (bottom) for truth (left), the CFM MLP (middle) and the MDN MLP (right), with the three seeds summed. Gray scale shows the logarithm of the density. Contours are at $10^{-3}$, $10^{-4}$ and $10^{-5}$ of the bin probability, gray for truth and colored for the model. The red dotted circle is the disk $\Delta R = 0.2$. The $(\Delta\eta, \Delta\phi)$ panels are drawn before the clamp of Sec.~\ref{sec:features} on $[-0.2, 0.2]^2$, so $47\%$ of the MDN's leaked samples ($49\%$ in seed 1) and $29\%$ of the CFM's fall outside the panel.}
\end{figure*}

The targets are continuous in four dimensions, and we claim no low-dimensional manifold.
What we can describe is the shape of the conditional distribution, which means its support and its joint correlations (Fig.~\ref{fig:joint_shapes}).

The matching puts $(\Delta\eta, \Delta\phi)$ inside the disk $\Delta R < 0.2$, and truth has no sample outside it.
Before the clamp of Sec.~\ref{sec:features} the MDN places $2.58 \pm 0.04\%$ of its samples outside and the CFM $0.62 \pm 0.11\%$ ($t = +26.4$), so the mixture leaks across the hard edge about four times as often as the flow.
The contours of $(\Delta\eta, \Delta\phi)$ show the MDN spilling over the edge of the disk, and the contours of the CFM follow those of truth.
The clamp moves every leaked sample onto the $\Delta R = 0.2$ boundary, so the reconstructed-jet tests of Sec.~\ref{sec:physics} see these samples sitting on the edge.

The joint shape is reproduced as well.
The correlation between the response and $\ln(m_{\mathrm{jet}}/p_T^{\mathrm{jet}})$ is $-0.259 \pm 0.001$ for gluon jets and $-0.244 \pm 0.001$ for $uds$ jets in truth.
For gluon jets the CFM gives $-0.258 \pm 0.002$ and the MDN $-0.254 \pm 0.002$, so both are within $0.005$ of truth and the CFM is closer.

\subsection{Jet-Physics Checks}
\label{sec:physics}

Matching marginals do not show that the jet depends on its parton in the right way, since the \texttt{Marginal} sampler matches them and carries no conditioning at all.
Table~\ref{tab:physics} therefore lists 13 tests that each probe a dependence on the conditioning.
They are computed from one sample per test jet and compared with the test truth on the same partons.

\begin{table*}[tp]
\caption{\label{tab:physics}Jet-physics tests of the CFM MLP and the MDN MLP. The Better column gives the direction in which a test improves. Truth vs truth is the floor, the same statistic between two halves of the truth (mean $\pm$ standard deviation over 15 splits), and a model at the floor cannot be told from truth. Model entries are the mean $\pm$ standard deviation over three seeds, and the last column gives the same-seed differences MDN $-$ CFM with the paired $t$ in parentheses ($^{*}$ for $|t| > 4.30$). The bias tests average the absolute difference between the model and truth medians over bins of $p_T^{\mathrm{parton}}$, and the ratio of widths averages the model-over-truth ratio of the 16th to 84th percentile ranges over the same bins. The color-charge ratio is the model-over-truth ratio of $\langle (m/p_T)^2 \rangle_g / \langle (m/p_T)^2 \rangle_{uds}$, averaged over seven $p_T^{\mathrm{parton}}$ bins from 50 to 170~GeV. The $\phi$ profile is the mean response in 36 bins of jet $\phi$ minus its global mean. It is compared through the Pearson correlation $r$ and through $\chi^2/\mathrm{ndf}$, the mean over the bins of $(\bar{y}_{0,\mathrm{model}} - \bar{y}_{0,\mathrm{truth}})^2 / (s_{\mathrm{model}}^2 + s_{\mathrm{truth}}^2)$ with $s$ the standard error of a bin. The pileup bias is the largest absolute difference of the median response over five pileup bins, and the pileup rise is the mean $m/p_T$ at \texttt{nTrueInt} 28 to 100 minus that at 0 to 15, model over truth. The response surface is the median over 30 $p_T^{\mathrm{parton}} \times |\eta|$ cells of the absolute difference of the median response of gluon jets. The dijet tests use events with exactly two matched jets, and the share outside $\Delta R < 0.2$ is taken before the clamp of Sec.~\ref{sec:features}. For the dijet mass, which the parton spectrum drives, the floor is an upper estimate of the noise of a model.}
\begin{ruledtabular}
\begin{tabular}{llrrrr}
Test & Better & Truth vs truth & CFM MLP & MDN MLP & Difference MDN $-$ CFM ($t$) \\
\hline
Response bias, gluon [$10^{-3}$] & lower & $0.97 \pm 0.15$ & $1.16 \pm 0.26$ & $1.78 \pm 0.18$ & $+0.62 \pm 0.40$ ($+2.7$) \\
Response bias, $uds$ [$10^{-3}$] & lower & $1.28 \pm 0.41$ & $1.24 \pm 0.24$ & $1.60 \pm 0.43$ & $+0.37 \pm 0.51$ ($+1.3$) \\
$\ln(m/p_T)$ trend bias [$10^{-3}$] & lower & $1.39 \pm 0.25$ & $1.32 \pm 0.13$ & $2.62 \pm 0.19$ & $+1.30 \pm 0.28$ ($+8.0^{*}$) \\
Ratio of response widths & closer to 1 & $0.999 \pm 0.001$ & $1.002 \pm 0.001$ & $0.995 \pm 0.009$ & $-0.007 \pm 0.010$ ($-1.1$) \\
Color-charge ratio, model/truth & closer to 1 & $1.000 \pm 0.002$ & $1.001 \pm 0.003$ & $1.000 \pm 0.008$ & $-0.002 \pm 0.010$ ($-0.3$) \\
$\phi$ profile, correlation $r$ & higher & $0.78 \pm 0.04$ & $0.72 \pm 0.09$ & $0.81 \pm 0.05$ & $+0.09 \pm 0.14$ ($+1.1$) \\
$\phi$ profile, $\chi^2$/ndf & closer to 1 & $1.13 \pm 0.24$ & $1.24 \pm 0.37$ & $0.89 \pm 0.29$ & $-0.35 \pm 0.65$ ($-0.9$) \\
Pileup, largest response bias [$10^{-3}$] & lower & $0.76 \pm 0.30$ & $0.80 \pm 0.22$ & $1.33 \pm 0.51$ & $+0.53 \pm 0.66$ ($+1.4$) \\
Pileup, $m/p_T$ rise, model/truth & closer to 1 & $1.01 \pm 0.04$ & $1.00 \pm 0.01$ & $1.00 \pm 0.05$ & $-0.01 \pm 0.06$ ($-0.2$) \\
Response surface, gluon [$10^{-3}$] & lower & $1.36 \pm 0.24$ & $1.59 \pm 0.29$ & $2.28 \pm 0.34$ & $+0.69 \pm 0.37$ ($+3.3$) \\
Dijet $m_{jj}$, $W_1$/median [\%] & lower & $0.25 \pm 0.09$ & $0.44 \pm 0.02$ & $0.39 \pm 0.06$ & $-0.05 \pm 0.06$ ($-1.6$) \\
$m_{jj}(\mathrm{jets})/m_{jj}(\mathrm{partons})$, $W_1$ [$10^{-3}$] & lower & $0.38 \pm 0.12$ & $17.80 \pm 0.24$ & $17.22 \pm 0.40$ & $-0.59 \pm 0.59$ ($-1.7$) \\
Share outside $\Delta R < 0.2$ [\%] & lower & $0.00 \pm 0.00$ & $0.62 \pm 0.11$ & $2.58 \pm 0.04$ & $+1.96 \pm 0.13$ ($+26.4^{*}$) \\
\end{tabular}
\end{ruledtabular}
\end{table*}

\begin{figure*}[tp]
\centering
\includegraphics[width=0.9\textwidth]{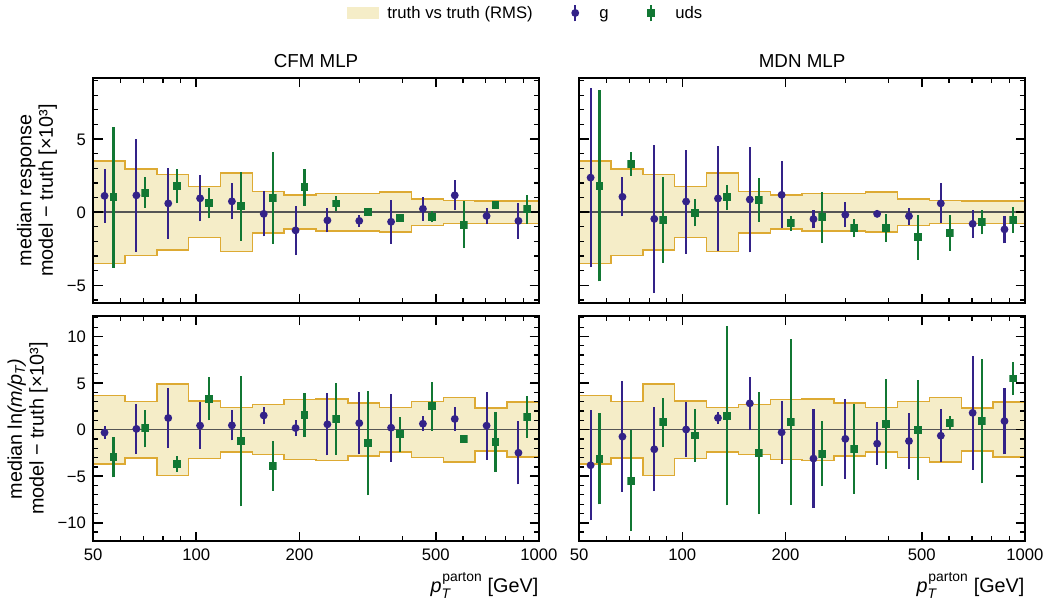}
\caption{\label{fig:jes_jer}Per-jet trends with $p_T^{\mathrm{parton}}$ for gluon and $uds$ jets, for the CFM MLP (left) and the MDN MLP (right). Median of the log response (top) and of $\ln(m_{\mathrm{jet}}/p_T^{\mathrm{jet}})$ (bottom), model minus truth. The yellow band is the root-mean-square difference between two halves of the truth. Markers show the mean over three seeds and bars the standard deviation over seeds.}
\end{figure*}

The first group tests the jet energy scale and resolution~\cite{khachatryan2017jet}, which we take as the median and the width of the response in bins of $p_T^{\mathrm{parton}}$ for each flavor (Fig.~\ref{fig:jes_jer}).
The CFM is within the spread of the floor on the response of gluon and $uds$ jets and on the trend of the mass fraction.
The MDN is above the floor for gluons, and the mass trend is the one trend on which the families differ resolvably.
Its mean absolute bias over the $p_T^{\mathrm{parton}}$ bins is $(1.32 \pm 0.13) \times 10^{-3}$ for the CFM and $(2.62 \pm 0.19) \times 10^{-3}$ for the MDN, with a floor of $(1.39 \pm 0.25) \times 10^{-3}$ ($t = +8.0$).
These biases are a few parts in a thousand, about two orders of magnitude below the 16th to 84th percentile band of truth in $\ln(m_{\mathrm{jet}}/p_T^{\mathrm{jet}})$, which is 0.4 to 0.7 wide.
Both models reproduce the width of the response, with a model-over-truth ratio of $1.002 \pm 0.001$ for the CFM and $0.995 \pm 0.009$ for the MDN.

The second group tests dependences that enter through one part of the conditioner.
Gluon jets are heavier than light-quark jets~\cite{gallicchio_quark_2011}, and both models reproduce this color-charge dependence of the jet mass to within the floor.
The detector leaves a structure in the jet azimuth $\phi$ that only the Fourier features can carry.
In truth the seed-averaged mean response varies with the jet $\phi$ by about $12 \times 10^{-3}$ from the lowest to the highest bin, and two halves of the truth correlate at $0.78 \pm 0.04$ in this profile, which is the ceiling for a model at this sample size.
The CFM reaches $0.72 \pm 0.09$ and the MDN $0.81 \pm 0.05$, while a \texttt{LookupTable}, which has no $\phi$ input, gives $-0.10 \pm 0.14$.
Pileup raises the mean mass fraction, and the rise in the models over that in truth is $1.00 \pm 0.01$ for the CFM and $1.00 \pm 0.05$ for the MDN.

\begin{figure*}[tp]
\includegraphics[width=\textwidth]{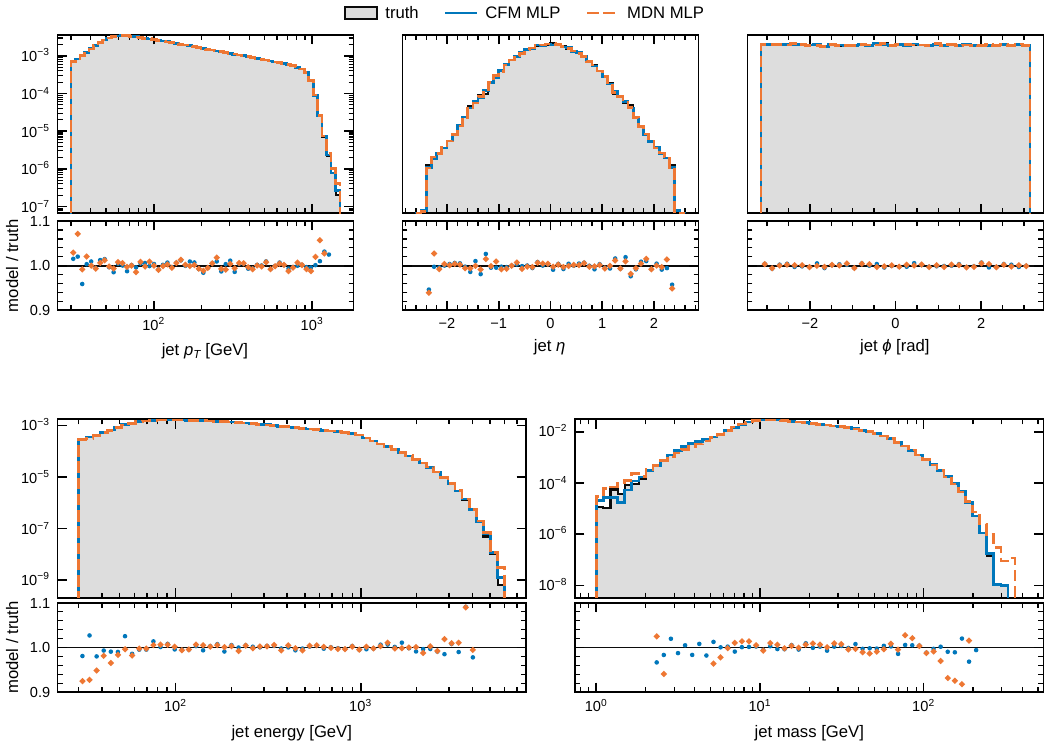}
\caption{\label{fig:jet_kinematics}Reconstructed jet $p_T$, $\eta$, $\phi$, energy and mass for truth, the CFM MLP and the MDN MLP, with the ratio of each model to truth below. The three seeds are summed. Ratio panels show bins with at least 300 truth entries and clip to $[0.9, 1.1]$ (7 of 46 MDN jet-mass bins and 1 of 58 MDN $p_T$ bins lie outside).}
\end{figure*}

The reconstructed jet spectra follow (Fig.~\ref{fig:jet_kinematics}).
The largest relative deviation of the jet mass histogram, over bins with at least 100 truth jets, is $0.11 \pm 0.03$ for the CFM and $0.46 \pm 0.16$ for the MDN against a floor of $0.20 \pm 0.10$, and the MDN departs most in the tails of the jet mass.

Overall, the CFM is within the spread of the floor on every per-jet trend test.
The MDN is at the floor on the color-charge ratio, the $\phi$ structure and the pileup rise, and above it on the gluon response and the mass trend.
Only the mass trend and the share outside the matching disk differ resolvably between the two models.
The binned trend tests cannot tell a neural surrogate from a \texttt{LookupTable}, which holds the binned medians by construction and also sits at the floor on them.

\subsection{The Per-Jet Limit in the Dijet Mass}
\label{sec:dijet}

\begin{figure*}[tp]
\centering
\includegraphics[width=\textwidth]{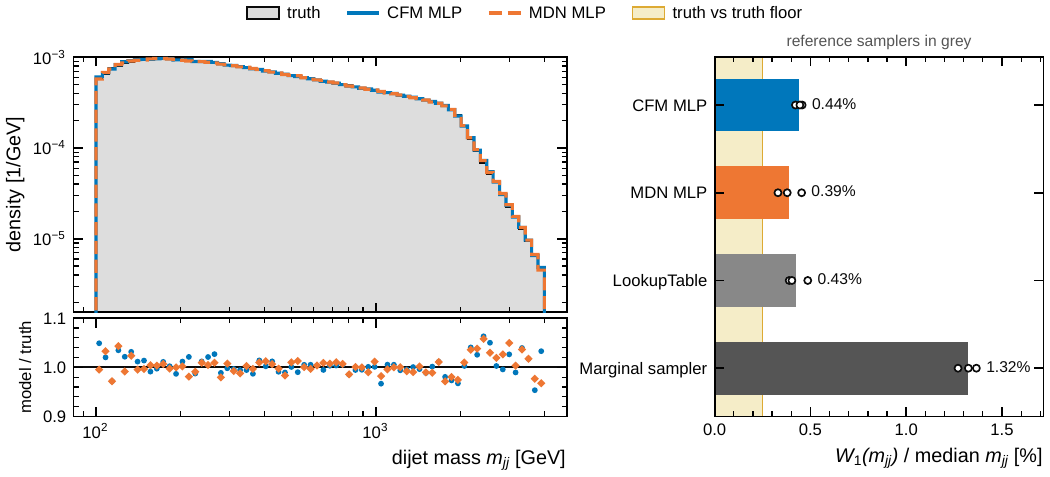}\par\medskip
\includegraphics[width=\textwidth]{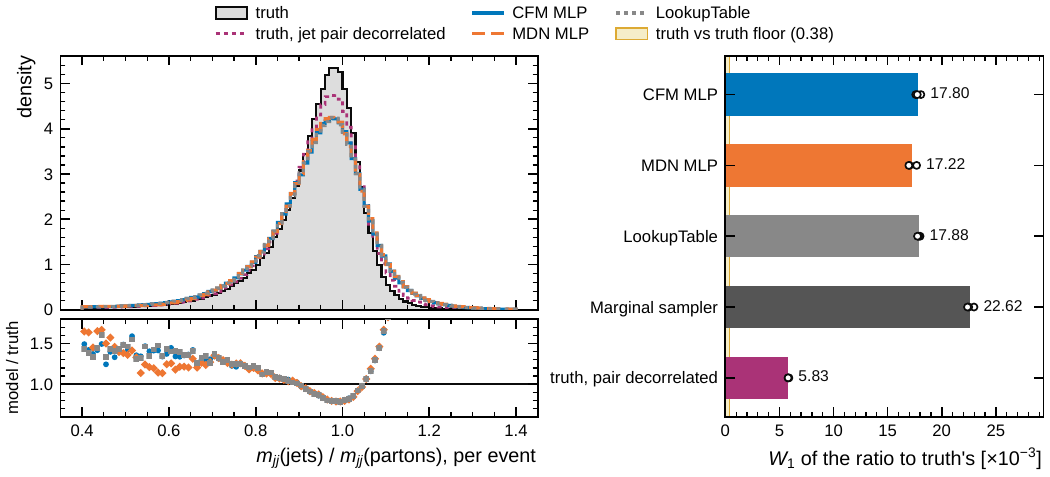}
\caption{\label{fig:dijet}Top: dijet mass $m_{jj}$ of events with exactly two matched jets for truth, the CFM MLP and the MDN MLP, with the ratio to truth below, and $W_1(m_{jj})$ divided by the median $m_{jj}$ for the two models and the reference samplers (right). Bottom: per-event ratio $m_{jj}(\mathrm{jets})/m_{jj}(\mathrm{partons})$ for truth, truth with the correlation between the two jets removed (purple, dotted), the CFM MLP, the MDN MLP and the \texttt{LookupTable}, with the ratio to truth below, and $W_1$ of the ratio for those samplers, the \texttt{Marginal} sampler and the decorrelated truth (right, units of $10^{-3}$). The three seeds are summed in the distributions, ratio panels show bins with at least 300 truth entries and clip to $[0.9, 1.1]$ (top) and $[0.6, 1.8]$ (bottom, with 12 of 82 tail bins above $1.8$), circles show single seeds, and the yellow band is the truth-vs-truth floor, which is 0.38 for the ratio.}
\end{figure*}

The dijet mass tests something that a per-jet conditioner cannot carry.
We use test events with exactly two matched jets, about 364,000 per seed.
The inclusive $m_{jj}$ spectrum is close to truth (Fig.~\ref{fig:dijet}, top).
Its $W_1$ distance to truth, relative to the median, is $(0.44 \pm 0.02)\%$ for the CFM, $(0.39 \pm 0.06)\%$ for the MDN and $(0.43 \pm 0.05)\%$ for the \texttt{LookupTable}, against a floor of $(0.25 \pm 0.09)\%$, and the two models do not differ resolvably ($t = -1.6$).
The partons fix most of $m_{jj}$, however, since the truth $m_{jj}$ of the jets is $0.958$ of the $m_{jj}$ of the partons at the median.
The test that removes the partons' share is the per-event ratio $m_{jj}(\mathrm{jets})/m_{jj}(\mathrm{partons})$ (Fig.~\ref{fig:dijet}, bottom), and every per-jet sampler fails it alike.
The $W_1$ distance of the ratio to truth is $(17.80 \pm 0.24) \times 10^{-3}$ for the CFM, $(17.22 \pm 0.40) \times 10^{-3}$ for the MDN and $(17.88 \pm 0.12) \times 10^{-3}$ for the \texttt{LookupTable}, which is 45 to 47 times the floor of $(0.38 \pm 0.12) \times 10^{-3}$.
The ratio the models draw is too wide, with a 16th to 84th percentile half-width of $0.1082$ for the CFM against $0.0886$ in truth.

We see two causes, and both lie outside a per-jet conditioner.
The first is a correlation between the two jets of an event.
In truth their $\Delta\phi$ residuals are anticorrelated, with a correlation coefficient of $-0.309 \pm 0.002$, while every model has none.
Removing the correlation from truth, by permuting the targets of the second jet within cells of $p_T^{\mathrm{parton}}$, $|\eta|$ and flavor, gives a $W_1$ of $(5.83 \pm 0.04) \times 10^{-3}$, about a third of the gap.
The second is the event topology.
In truth the jets in events with exactly two matched jets have a narrower response than other jets at the same $p_T^{\mathrm{parton}}$, with a ratio of widths of $0.744 \pm 0.002$, and every model gives about 1 because the conditioner does not carry the topology.
That these two effects together account for the whole gap is consistent with the data but untested, since no control removes both.
The dijet mass therefore measures the per-jet factorization of the task and not the difference between the families, and it limits what either surrogate can say about multi-jet observables.

\subsection{Zero-Shot Transfer to \texorpdfstring{$Z \to q\bar{q}$}{Z to qq-bar}}
\label{sec:zeroshot}

To test whether the models learned $p(\mathrm{jet} \mid \mathrm{parton})$ and not only the QCD distribution, we apply them without any retraining to the decay $Z \to q\bar{q}$.
The conditioning distribution then changes, since there are only quark partons and a different $p_T$ spectrum, while the conditional density should carry over if the jet depends on the parton only through the conditioning.
We use CMS Open Data record 74912~\cite{cms_collaboration_zjetstoqq_ht-200to400_tunecp5_13tev_madgraphmlm-pythia8_2024}, a \textsc{MadGraph}+\textsc{Pythia}~8 sample with $200 < H_T < 400$~GeV from the same campaign as the QCD sample.
The partons are the two $Z$ daughters, and we keep the $544{,}722$ events with exactly two matched $Z$-decay jets and both partons inside the training window (App.~\ref{app:data_z}).

\begin{figure*}[tp]
\includegraphics[width=\textwidth]{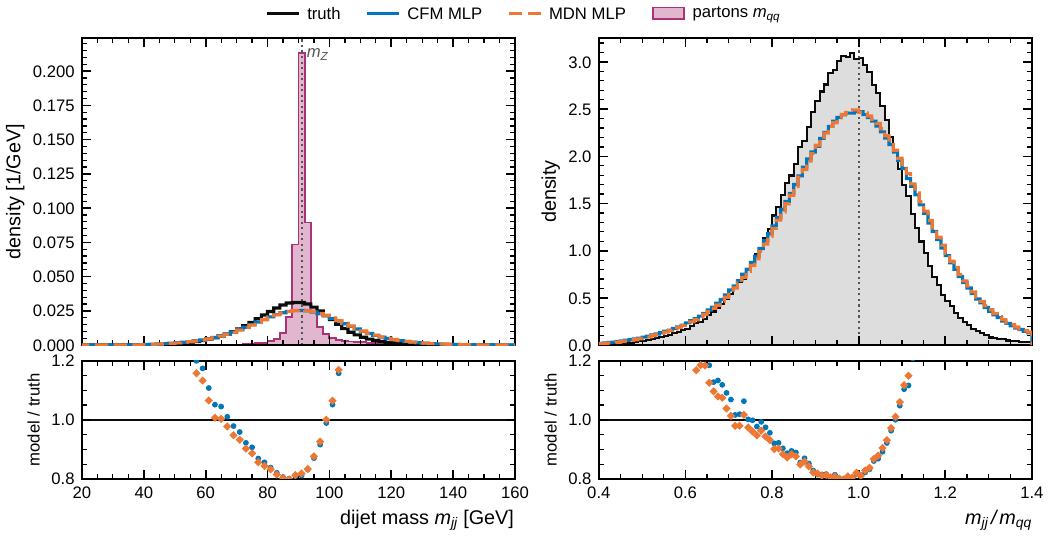}
\caption{\label{fig:z_dijet_mass}Zero-shot transfer to $Z \to q\bar{q}$. Left: dijet mass $m_{jj}$ of the two jets for truth (black line), the CFM MLP and the MDN MLP, with the mass $m_{q\bar{q}}$ of the parton pair in purple and the $Z$ mass as the dotted line. Right: the ratio $m_{jj}/m_{q\bar{q}}$, with truth as the gray histogram. The ratio of each model to truth is shown below. Events have exactly two matched $Z$-decay jets, and the models are the same QCD-trained checkpoints used above, with the three seeds summed.}
\end{figure*}

In truth the dijet mass of the two jets peaks at the $Z$ mass, and both models put the mode at the same place within the 1~GeV resolution of the binned mode (Fig.~\ref{fig:z_dijet_mass} and Table~\ref{tab:zeroshot}).
As predicted by the per-jet limit of Sec.~\ref{sec:dijet}, the peak is too wide.
The half-width of $m_{jj}/m_{q\bar{q}}$ is $1.24\times$ that of truth for both models, against $1.22\times$ for the same statistic on QCD dijets, and the two families do not differ resolvably ($t = -0.7$).
The excess on $Z$ is therefore close to the excess on QCD.

\begin{table*}[tp]
\caption{\label{tab:zeroshot}Zero-shot transfer to $Z \to q\bar{q}$ ($200 < H_T < 400$~GeV): position and width of the dijet mass. The QCD-trained CFM MLP and MDN MLP are used without training on events with exactly two matched $Z$-decay jets, with 5 samples per jet and the statistics averaged over the draws. The mass $m_{q\bar{q}}$ of the two $Z$-daughter partons is the input of the models. The mode is the center of the highest 2~GeV bin (0.01 for the ratio), so it is resolved to 1~GeV (0.005) at best. The half-width is (84th $-$ 16th percentile)/2. The $\pm$ is the standard deviation over three seeds, and MDN $-$ CFM is paired by seed, with $t$ in parentheses. The floor is $W_1$ between two random halves of the events (mean of 5 splits).}
\begin{ruledtabular}
\begin{tabular}{lrrrrrr}
 & \multicolumn{3}{c}{$m_{jj}$ [GeV]} & \multicolumn{2}{c}{$m_{jj}/m_{q\bar{q}}$} & $W_1(m_{jj})$ \\
 & median & mode & half-width & median & half-width & /median [\%] \\
\hline
Partons, $m_{q\bar{q}}$ (input) & 91.25 & 91.00 & 2.33 & n/a & n/a & n/a \\
Truth (reco jets) & 88.42 & 91.0 & 13.10 & 0.965 & 0.134 & n/a \\
CFM MLP & $90.37 \pm 0.02$ & $90.6 \pm 0.7$ & $16.08 \pm 0.02$ & $0.985 \pm 0.000$ & $0.166 \pm 0.000$ & $3.22 \pm 0.01$ \\
MDN MLP & $90.70 \pm 0.33$ & $90.9 \pm 0.2$ & $16.03 \pm 0.16$ & $0.988 \pm 0.004$ & $0.165 \pm 0.002$ & $3.45 \pm 0.17$ \\
MDN $-$ CFM ($t$) & $+0.33$ ($+1.7$) & $+0.3$ ($+0.6$) & $-0.05$ ($-0.6$) & $+0.003$ ($+1.7$) & $-0.001$ ($-0.7$) & $+0.23$ ($+2.4$) \\
Truth vs truth (floor) & n/a & n/a & n/a & n/a & n/a & 0.06 \\
\end{tabular}
\end{ruledtabular}
\end{table*}

The models also move the median up, and we did not expect this.
Against the truth median of $88.4$~GeV the shift is $1.94 \pm 0.02$~GeV for the CFM and $2.27 \pm 0.33$~GeV for the MDN.
We do not know its cause.

The transfer is therefore partial.
The $W_1$ distances of the jet $p_T$, energy and mass marginals stay within about 2\% of the truth medians.
The median $m_{jj}$ also follows the mass of the parton pair, with a slope of $0.96 \pm 0.01$ for the CFM and $0.97 \pm 0.01$ for the MDN against $0.93$ in truth, where a sampler that ignored the conditioning would give a flat line.
But the $W_1$ of $m_{jj}$ is more than $50\times$ its truth-vs-truth floor for both models.
This is one sample, with one $H_T$ bin and one generator configuration.

\subsection{Outside the Training \texorpdfstring{$p_T^{\mathrm{parton}}$}{parton pT} Range}
\label{sec:extrapolation}

\begin{figure*}[tp]
\centering
\includegraphics[width=\textwidth]{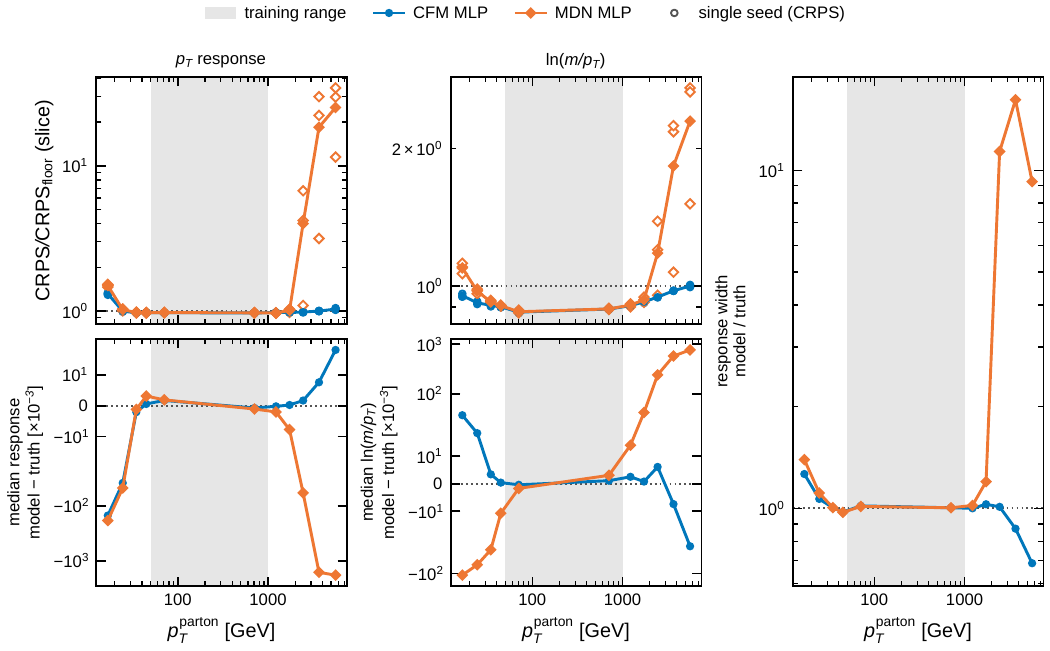}
\caption{\label{fig:extrapolation}Extrapolation outside the training window for the CFM MLP and the MDN MLP. Top left and middle: \crpsratio{} with the floor of each $p_T^{\mathrm{parton}}$ slice's own truth marginal (labeled slice), for the $p_T$ response and for $\ln(m_{\mathrm{jet}}/p_T^{\mathrm{jet}})$, where 1 means no better than the marginal of the slice. Filled markers are means over three seeds and hollow markers single seeds. Bottom left and middle: median log response and median $\ln(m_{\mathrm{jet}}/p_T^{\mathrm{jet}})$, model minus truth, on a symmetric logarithmic axis. Right: ratio of the response widths, model over truth. The gray band is the training range, and both axes of the CRPS and width-ratio panels are logarithmic.}
\end{figure*}

The training window is $50 \le p_T^{\mathrm{parton}} < 1000$~GeV, while the dataset reaches from 14.6 to 6480~GeV.
We sample from the existing checkpoints, without retraining, on parton-jet pairs outside the window (Fig.~\ref{fig:extrapolation}), with up to 10,000 jets in each slice of $p_T^{\mathrm{parton}}$ and 20 samples per jet.
Here we report \crpsratio{} rather than the skill $S$, because the ratio of a failing model reaches 34 in one seed and needs a logarithmic axis. The floor is taken from the slice's own truth marginal, so a ratio of 1 means no better than knowing the slice, and these values cannot be compared with the skill of Table~\ref{tab:families}, which uses the global floor.

Above the window the CFM degrades slowly.
For the $p_T$ response it scores $0.976 \pm 0.002$ at 1000 to 1500~GeV and $1.031 \pm 0.015$ at 4500 to 7000~GeV.
In that top slice its median response stays within $(18 \pm 4) \times 10^{-3}$ of truth, but its response is too narrow, at $0.69 \pm 0.02$ times the width of truth.
The MDN does not extrapolate.
At 1000 to 1500~GeV it still scores $0.969$, $0.972$ and $0.969$ on the three seeds.
At 2000 to 3000~GeV it scores $4.20$, $6.73$ and $1.09$, and at 3000 to 4500~GeV $22.2$, $29.9$ and $3.2$.
It breaks down above 2~TeV on two of the three seeds and above 3~TeV on all three.
The mixture parameters show how the breakdown happens (Fig.~\ref{fig:internals}, left, in App.~\ref{app:internals}).
In every seed the component with the smallest weight on the test jets, about 0.02, describes the low tail of the response.
Its mean log response is about $-1.0$ at 50 to 100~GeV and falls with $p_T^{\mathrm{parton}}$ to $-2.4$ to $-2.8$ in the top slice, a jet with 6 to 9\% of the parton $p_T$, while its weight stays at or below 0.032 inside the training window.
Above 2~TeV its weight grows, to 0.94, 0.99 and 0.47 in the top slice of the three seeds.
While it shares the weight with the other components the predicted response is far too wide, and once it dominates the whole response moves down to it.
In seed 3 it switches on one slice later, and that seed still has a \crpsratio{} (slice) of 1.09 on the $p_T$ response at 2 to 3~TeV.
Why the network moves the weight to this component outside the training window we do not test.

Below the window both models fail, mostly for a reason that neither could learn.
The jets in this sample are stored only above $p_T = 15$~GeV.
For partons of 14.6 to 20~GeV, a jet is therefore kept only when its response fluctuates upward, and the median response of truth is $1.11$ there, against $0.92$ at 30 to 40~GeV.
In the training window this cut hardly matters, so the models keep the response they learned there, and their median log response is too low by $(151 \pm 5) \times 10^{-3}$ for the CFM and $(186 \pm 9) \times 10^{-3}$ for the MDN.
When we apply the same 15~GeV cut to the model samples, the bias falls to $(35 \pm 5) \times 10^{-3}$ and $(48 \pm 4) \times 10^{-3}$, so the cut explains about three quarters of it.
We do not test where the rest comes from.
At 20 to 30~GeV a smaller bias remains, and from 30~GeV on both models are back at the level of an in-range control slice.

\section{Coupling Ablation}
\label{sec:couplings}

Pairing noise and targets by optimal transport is a common way to straighten the flow and so to sample with fewer solver steps~\cite{tong_improving_2024, pooladian_multisample_2023}.
In this section we ask what it costs a conditional surrogate.
Every model here is the CFM MLP, and only the pairing of noise and target in a training batch changes.
No coupling trained on three seeds is resolvably better than independent pairing in conditional skill or in likelihood.
The solver steps that OT saves come with a worse mass marginal.
And the partial failures are hard to see with global calibration diagnostics.
This is why the surrogates of Sec.~\ref{sec:core} use independent pairing.

\subsection{The Couplings}
\label{sec:coupling_models}

A coupling rule only reorders the noise draws $x_0$ within a training batch, and the conditioning vector $c_i$ and target $x_{1,i}$ of row $i$ are never separated.
All OT couplings use exact linear assignment on consecutive 256-row chunks, with a transport cost equal to the squared Euclidean distance in target space scaled by the training-split standard deviations $\sigma_d$,
\begin{equation}
    C_{ij} = \sum_{d=0}^{3} \left(\frac{x_{0,i,d} - x_{1,j,d}}{\sigma_d}\right)^{\!2}.
    \label{eq:ot_cost}
\end{equation}
We compare independent pairing with five OT variants.
Minibatch OT assigns on chunks of the full batch and ignores $c$.
The three binned variants assign only within 14 log-spaced $p_T^{\mathrm{parton}}$ bins, within the four flavor groups $uds$, $c$, $b$ and $g$, or within their 56 joint cells.
Conditional OT adds a conditioner penalty to the cost,
    \begin{equation}
        C_{ij}^{\mathrm{cond}} = C_{ij} + \beta\,\lVert \tilde{c}_i - \tilde{c}_j \rVert_2^2,
        \label{eq:cot_cost}
    \end{equation}
where $\tilde{c}$ restricts $c$ to the three $z$-scored continuous variables ($\ln p_T^{\mathrm{parton}}$, $|\eta^{\mathrm{parton}}|$, \texttt{Pileup\_nTrueInt}) and the six flavor one-hots.
The penalty has the form of the conditional coupling of Cheng and Schwing~\cite{cheng_curse_2025}, who use a cosine distance between conditions, and the binned variants match their infinite penalty between different discrete conditions.
We scan $\beta \in \{0.6, 5, 20, 65\}$ on seed 1 and train the smallest value whose validation skill $S$ is at most $0.002$ below that of independent pairing, $\beta = 5$, on all three seeds (App.~\ref{app:coupling}).
The other three values are single-seed runs, marked with $^{\dagger}$ in Table~\ref{tab:couplings} and Fig.~\ref{fig:cpl_matrix}.
Differences to independent pairing are paired by seed and called resolved when $|t| > 4.30$.

\subsection{Lost Conditioning}
\label{sec:cpl_skill}

\begin{figure*}[tp]
\includegraphics[width=\textwidth]{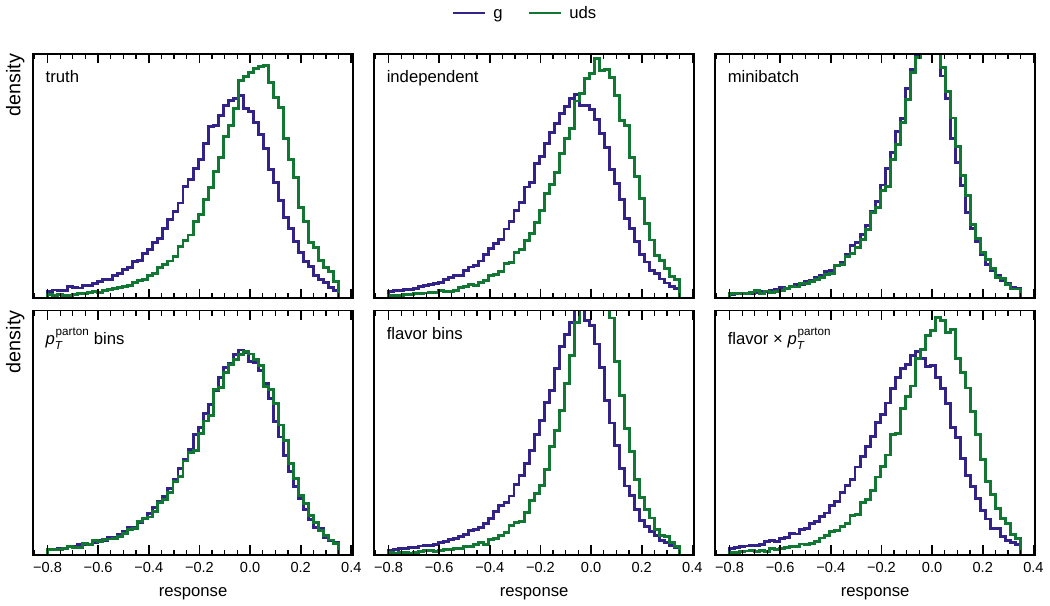}
\caption{\label{fig:cpl_fiducial}Distribution of the log response of gluon and $uds$ jets with $90 \le p_T^{\mathrm{parton}} \le 110$~GeV and $|\eta^{\mathrm{parton}}| < 2.4$, for truth, independent pairing and four couplings. The three seeds are summed.}
\end{figure*}

Table~\ref{tab:couplings} gives the skill that each coupling retains, which is its $S$ divided by that of independent pairing.
Minibatch OT keeps little of the conditioning.
It retains $23.4\%$ of the skill on the $p_T$ response and $22.6\%$ on the mass fraction.
The loss of the flavor dependence can be seen directly (Fig.~\ref{fig:cpl_fiducial}).
The log responses of gluon and $uds$ jets differ in truth and under independent pairing, and they lie on top of each other for minibatch OT and for $p_T^{\mathrm{parton}}$-binned OT.
Minibatch OT moves the noise of $99.6\%$ of the rows, its cost ignores the conditioner, and the partners it chooses are as random as uniform draws.
Among the re-paired rows $53.2 \pm 0.4\%$ have a partner of another flavor group, against $52.7\%$ for a uniformly random partner.

\begin{table*}[tp]
\caption{\label{tab:couplings}Noise-to-target couplings on the CFM MLP. The skill retained is $S/S_{\mathrm{independent}}$, from the seed means, with the global floor, 50 samples for each of the first 50,000 test jets and 100 midpoint steps. Re-paired is the percentage of rows whose noise the coupling moves, and cost is the transport cost as a percentage of independent pairing's, both from six training batches. All couplings are OT couplings except independent pairing. The two difference columns are coupling minus independent pairing, in units of $10^{-3}$ ($S$ of the mass fraction) and $10^{-3}$ nats per jet (Richardson log-likelihood), with higher better in both, as the mean $\pm$ the standard deviation of the same-seed differences, with $^{*}$ marking $|t| > 4.30$. Kept is the percentage of the truth $g - uds$ mean response that the model keeps, in the fiducial window of Sec.~\ref{sec:target_tour}. Time is the training time per epoch, as a ratio to independent pairing's $14.04 \pm 0.04$~s. $^{\dagger}$ One seed, compared with seed-1 independent pairing and without a standard deviation.}
\begin{ruledtabular}
\footnotesize
\begin{tabular}{lrrrrrrrrrr}
 & \multicolumn{4}{c}{Skill retained (\%)} & & & & & & \\
\cline{2-5}
Coupling & $p_T$ & $\Delta\eta$ & $\Delta\phi$ & mass & Re-paired & Cost & $\Delta S$, m & $\Delta$ log-lik. & Kept & Time \\
\hline
independent & 100.0 & 100.0 & 100.0 & 100.0 & 0.0 & 100.0 & n/a & n/a & 99.2 & $1\times$ \\
minibatch & 23.4 & 26.8 & 32.5 & 22.6 & 99.6 & 15.4 & $-221.2 \pm 1.8^{*}$ & $-323.8 \pm 2.5^{*}$ & 9.9 & $2.83\times$ \\
$p_T^{\mathrm{parton}}$-binned & 44.3 & 48.8 & 81.6 & 77.9 & 99.6 & 20.6 & $-63.3 \pm 1.8^{*}$ & $-122.3 \pm 0.9^{*}$ & 8.2 & $3.10\times$ \\
flavor-binned & 79.5 & 47.0 & 62.6 & 47.8 & 99.6 & 18.0 & $-149.2 \pm 1.4^{*}$ & $-233.8 \pm 3.6^{*}$ & 84.6 & $3.09\times$ \\
flavor $\times$ $p_T^{\mathrm{parton}}$-binned & 94.2 & 66.8 & 99.9 & 94.4 & 99.4 & 23.3 & $-16.0 \pm 0.7^{*}$ & $-41.5 \pm 0.5^{*}$ & 99.4 & $3.03\times$ \\
cond. OT, $\beta = 0.6$ $^{\dagger}$ & 61.6 & 71.5 & 80.9 & 72.5 & 90.5 & 24.8 & $-78.3$ & $-123.7$ & 26.8 & $4.70\times$ \\
cond. OT, $\beta = 5$ & 99.3 & 98.8 & 99.9 & 99.6 & 51.6 & 61.0 & $-1.1 \pm 0.1^{*}$ & $-2.3 \pm 0.8^{*}$ & 95.0 & $4.43\times$ \\
cond. OT, $\beta = 20$ $^{\dagger}$ & 100.1 & 100.3 & 100.2 & 100.0 & 19.2 & 84.9 & $-0.0$ & $+1.6$ & 98.5 & $4.26\times$ \\
cond. OT, $\beta = 65$ $^{\dagger}$ & 100.1 & 100.5 & 99.7 & 100.0 & 5.0 & 95.7 & $-0.0$ & $+1.2$ & 98.8 & $4.20\times$ \\
\end{tabular}
\end{ruledtabular}
\end{table*}

Each binning protects the skill that depends on the variable it bins.
Binning by $p_T^{\mathrm{parton}}$ keeps $77.9\%$ of the mass skill but only $44.3\%$ of the $p_T$ response skill.
Binning by flavor does the reverse, with $79.5\%$ on the response and $47.8\%$ on the mass, and binning by both keeps $94.2\%$ and $94.4\%$.
This is the pattern that the dependences of Sec.~\ref{sec:target_tour} suggest, although the comparison is post hoc.
Conditional OT moves from one end to the other as $\beta$ grows and the re-paired fraction falls.
One seed at $\beta = 0.6$ retains $61.6\%$ of the $p_T$ skill, and three seeds at $\beta = 5$ retain $99.3\%$.
At $\beta = 5$ the coupling is close to independent pairing but not equal to it.
It is resolved worse in the mass skill ($\Delta S = -1.08 \pm 0.13$ in units of $10^{-3}$, $t = -13.9$) and in the mass $W_1$ ($5.28 \pm 0.44$ against $0.73 \pm 0.15$ in units of $10^{-3}$, $t = +15.3$).
The single-seed runs at $\beta = 20$ and 65 cannot be told from independent pairing, and we do not call them better.
No coupling with three seeds is resolvably better than independent pairing on any of the four targets in $S$ or in log-likelihood, and the exact assignment on the CPU makes a training epoch $2.83$ to $4.70$ times as long.

\begin{figure*}[tp]
\includegraphics[width=\textwidth]{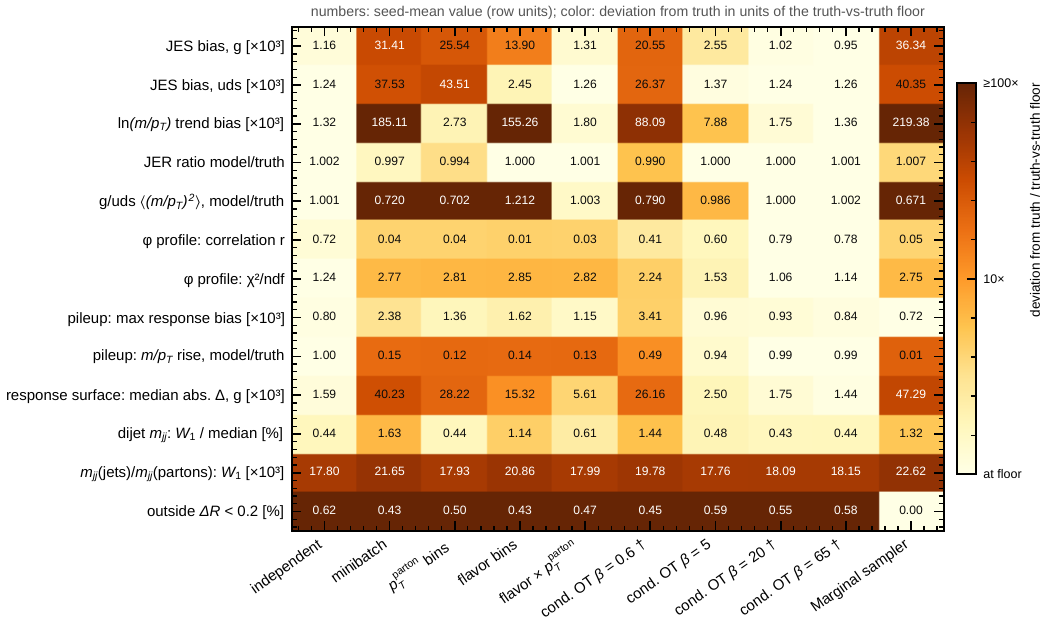}
\caption{\label{fig:cpl_matrix}Physics tests for independent pairing, the couplings and the \texttt{Marginal} sampler. Numbers are seed means in the units of the row. Color is the deviation from truth in units of the truth-vs-truth floor of that test, on a logarithmic scale. $^{\dagger}$ One seed.}
\end{figure*}

A coupling can also lose conditioning that the global scores hardly notice (Fig.~\ref{fig:cpl_matrix}).
Flavor $\times$ $p_T^{\mathrm{parton}}$-binned OT is the instructive case.
It keeps $94.2\%$ of the $p_T$ response skill, and its $p_T$ marginal passes, with a $W_1$ at $1.26$ times the noise floor.
Yet it loses two dependences that the conditioner carries and that its bins do not.
Its rise of the mass fraction with pileup is $0.13 \pm 0.02$ of that in truth, against $1.00 \pm 0.01$ for independent pairing, and its $\phi$ profile correlates with truth at $0.03 \pm 0.25$ against $0.72 \pm 0.09$.
Flavor-binned OT fails in another way.
Pairing within a flavor but across $p_T^{\mathrm{parton}}$ lets a model learn one mass distribution for each flavor, and the ratio of the mean mass fractions of gluon and $uds$ jets overshoots to $1.374 \pm 0.003$, against $1.240 \pm 0.003$ in truth.
The same ratio for the training jets of each flavor pooled over 50 to 1000~GeV is $1.384 \pm 0.000$.
The data support this reading but do not test it.

\subsection{Solver Steps}
\label{sec:cpl_steps}

\begin{figure*}[tp]
\includegraphics[width=\textwidth]{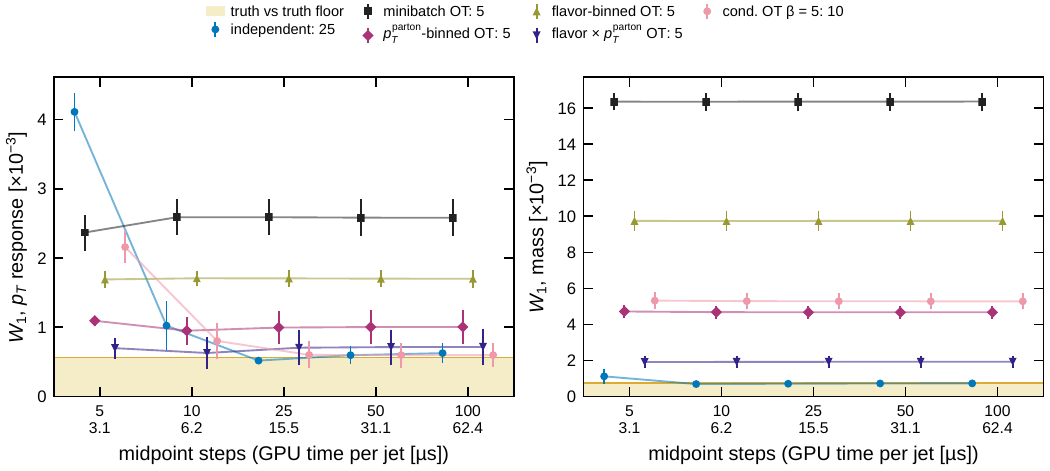}
\caption{\label{fig:cpl_steps}$W_1$ of the $p_T$ response (left) and of the mass fraction (right) against the number of midpoint steps, for the couplings with three seeds. Markers are means over seeds and bars the standard deviation over seeds. The number in each legend entry is the converged step count of the rule in the text. The second line of the tick labels is the measured GPU time per jet in $\mu$s at batch size 4096. The yellow band is the truth-vs-truth floor.}
\end{figure*}

OT is used for the steps it saves, so we evaluate every run of the coupling ablation at 5, 10, 25, 50 and 100 midpoint steps with the same noise draws.
The skill $S$ barely moves with the step count, by at most $1.6 \times 10^{-4}$ in any seed.
$W_1$ does move, and independent pairing is the coupling that needs more steps (Fig.~\ref{fig:cpl_steps}).
We call a coupling converged at the smallest step count for which, in every seed and on every target, $S$ falls short of its value at 100 steps by at most $10^{-4}$ and $W_1$ exceeds its value at 100 steps by at most one truth-vs-truth noise floor.
Independent pairing converges at 25 steps, minibatch OT and every binned OT coupling at 5 steps, and conditional OT at $\beta = 5$ at 10 steps.
At 5 steps every OT coupling has a lower $W_1$ on the $p_T$ response than independent pairing.
The OT couplings also have far straighter sampling paths (Fig.~\ref{fig:internals}, right, in App.~\ref{app:internals}).
We take the straightness measure of Ref.~\cite{liu_flow_2023}, the mean squared difference between the velocity of each midpoint step and the straight line from the noise to the sample, and divide it by the mean squared length of that line, with every target in units of its training standard deviation, so that 0 means straight paths.
On 10,000 test jets per seed it is $1.22 \pm 0.02$ for independent pairing, $0.41 \pm 0.01$ for conditional OT at $\beta = 5$, and 0.026 to 0.051 for minibatch OT and the three binned couplings.
The order is that of the step counts at which they converge, 25, 10 and 5.
Straight paths need fewer steps for the same integration error, which is consistent with the step counts above, but we do not test the link directly.

The cheaper sampler is a worse one, because the rule asks that a model reproduces itself and not that it matches independent pairing.
At their converged step counts none of the couplings with three seeds reaches the mass $W_1$ that independent pairing has at 25 steps, $(0.71 \pm 0.13) \times 10^{-3}$.
The closest is flavor $\times$ $p_T^{\mathrm{parton}}$-binned OT at 5 steps with $(1.91 \pm 0.31) \times 10^{-3}$, and minibatch OT has $(16.36 \pm 0.49) \times 10^{-3}$.
In time, independent pairing at 25 steps costs $15.52~\mu$s per jet and 5 steps of the same MLP velocity network cost $3.10~\mu$s.
Few steps with OT is therefore a compromise and not a free gain.

\subsection{Metrics That Detect Lost Conditioning}
\label{sec:cpl_metrics}

Four of the metrics of Sec.~\ref{sec:core} resolve all five degraded couplings with three seeds.
They are the skill $S$ of the mass fraction, the log-likelihood, the Fr\'echet physics distance of the targets together with the conditioning variables, and the mass $W_1$.
Global calibration diagnostics catch the most collapsed couplings and miss the partial ones.
The HDR maximum deviation resolves minibatch OT and flavor-binned OT ($t = +11.1$ and $+6.3$).
It does not separate $p_T^{\mathrm{parton}}$-binned OT, flavor $\times$ $p_T^{\mathrm{parton}}$-binned OT or conditional OT at $\beta = 5$ from independent pairing ($t = -2.0$, $-0.2$ and $-1.8$), although $p_T^{\mathrm{parton}}$-binned OT keeps only $8.2\%$ of the gluon minus $uds$ response split.
This is what one expects of calibration diagnostics, since a forecast that follows the marginal and ignores the conditioning is calibrated on average~\cite{gneiting_probabilistic_2007}.

\begin{figure*}[tp]
\includegraphics[width=\textwidth]{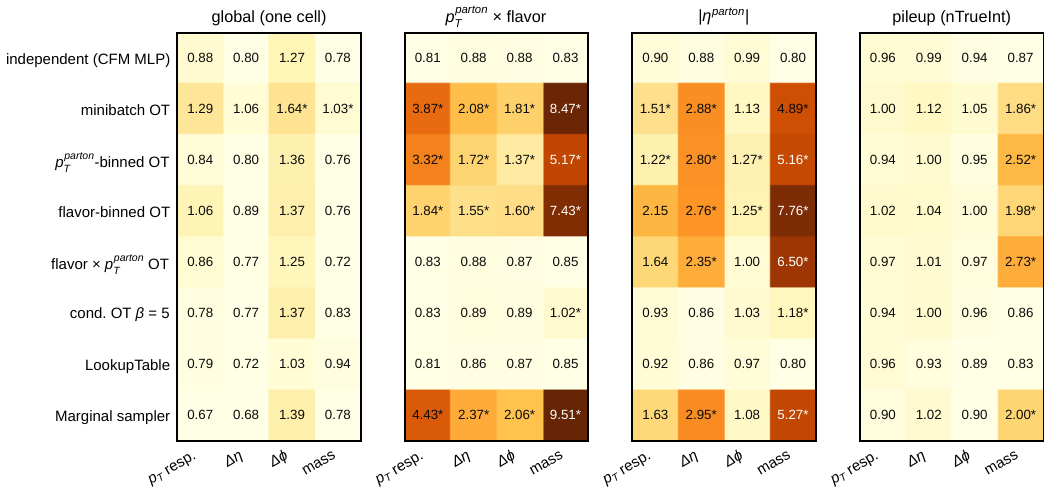}
\caption{\label{fig:cell_cal}PIT calibration within conditioning cells, for each model and cell set. Each entry is the mean over cells of $\sqrt{n}$ times the Kolmogorov-Smirnov distance of the PIT from uniform, with $n$ the number of jets in a cell. The floor, from a model sample ranked in place of the truth, is 0.76 to 0.99 for the different cell sets and targets. Color shows the entry divided by its floor on a logarithmic scale, from the floor or below (lightest) to ten times the floor or more (darkest), and $^{*}$ marks entries resolved worse than independent pairing ($t > 4.30$).}
\end{figure*}

Calibration within conditioning cells does catch the partial failures, each along the axis it lost (Fig.~\ref{fig:cell_cal}).
Within every cell with at least 100 jets, we compute the Kolmogorov-Smirnov distance from uniform of the probability integral transform (PIT), the rank of the truth among the samples.
This follows Hamill~\cite{hamill_interpretation_2001}, who showed that a pooled rank histogram can be flat even when every single forecast is biased.
We multiply it by the square root of the cell size, so that cells of different sizes can be averaged, and take the mean over cells.
A model sample used in place of the truth is calibrated by construction and sets the floor.
With all jets as one cell, only minibatch OT is resolved on the mass ($t = +5.4$).
In cells of $p_T^{\mathrm{parton}} \times$ flavor, $p_T^{\mathrm{parton}}$-binned OT, which has lost the flavor, fails on the response, with $3.32 \pm 0.08$ against $0.81 \pm 0.04$ for independent pairing.
Flavor $\times$ $p_T^{\mathrm{parton}}$-binned OT passes there, because these are its own pairing bins.
It fails in cells of $|\eta^{\mathrm{parton}}|$, with $6.50 \pm 0.15$ against $0.80 \pm 0.13$ on the mass, and in cells of pileup.
A cell set therefore catches lost conditioning only along the axes that it resolves.
We check cells of $p_T^{\mathrm{parton}} \times$ flavor, of $|\eta^{\mathrm{parton}}|$ and of pileup, but not of parton $\phi$, whose detector structure is too small to test with $50{,}000$ jets.

\section{Backbone Ablation}
\label{sec:backbones}

This section tests whether gated, normalized or bottleneck residual blocks improve either family over the plain six-layer MLP.
Every variant has depth 6 and a hidden width chosen so that its parameter count stays within $\pm 2\%$ of the baseline MLP of its family (Table~\ref{tab:backbones_results}), and Appendix~\ref{app:arch} gives the update rules and draws the blocks (Fig.~\ref{fig:backbones}).
The CFM variants are SwiGLU units~\cite{shazeer_glu_2020} with a LayerNorm after every unit, the same units without it, AdaLN-Zero blocks~\cite{peebles_scalable_2023}, AdaLN-Zero with a SwiGLU feed-forward sublayer, that network with a direct linear path from the conditioner to every block (the physics bypass), and squeeze-expand bottleneck residual blocks~\cite{he_deep_2016}.
The MDN variants are SwiGLU and squeeze-expand.
Every CFM here uses independent pairing.

\begin{table*}[tp]
\caption{\label{tab:backbones_results}Backbone ablation. Every network has depth 6, every CFM uses independent pairing, and each variant is compared with the MLP of its own family. Width is the hidden width (the squeeze-expand bottleneck is 128), and Params is the parameter count with its difference to the MLP. Each $\Delta$ is the variant minus the MLP, as the mean $\pm$ standard deviation of the three same-seed differences, with the paired $t$ in parentheses ($^{*}$ for $|t| > 4.30$). $\Delta S$ is in units of $10^{-3}$ and $\Delta$ log-lik.\ in $10^{-3}$ nats per jet, and higher is better for both. The log-likelihood is the Richardson extrapolation for the CFM and the exact density for the MDN. The $p_T$ skill gain is $\Delta S$ divided by the $p_T$ skill of the MLP ($3.53\%$ for the CFM, $3.60\%$ for the MDN). Train and sample times are ratios to the MLP ($23.4$~min and $62.4~\mu$s per jet for the CFM, $21.1$~min and $0.437~\mu$s per jet for the MDN), with sampling at batch 4096 and 100 midpoint steps for the CFM. The CFM SwiGLU without LayerNorm ($^{\ddagger}$) does not train (Sec.~\ref{sec:swiglu_and_mdn_bb}), and the training time of AdaLN-Zero is the mean of two seeds because the first seed resumed after a crash.}
\footnotesize\centering
\begin{adjustbox}{max width=\textwidth}
\begin{tabular}{llrrrrrrrr}
\hline\hline
Family & Backbone & Width & Params (vs.\ MLP) & \shortstack[r]{$\Delta S$\\$p_T$ ($t$)} & $p_T$ skill gain & \shortstack[r]{$\Delta S$\\mass ($t$)} & $\Delta$ log-lik.\ ($t$) & Train time & Sample time \\
\hline
CFM & MLP (baseline) & 512 & $1{,}429{,}764$ & n/a & n/a & n/a & n/a & $1.00\times$ & $1.00\times$ \\
CFM & SwiGLU + LayerNorm & 360 & $1{,}448{,}548$ ($+1.3\%$) & $+0.79 \pm 0.16$ ($+8.4^{*}$) & $+2.2\%$ & $+0.04 \pm 0.06$ ($+1.0$) & $+9.19 \pm 0.91$ ($+17.4^{*}$) & $1.35\times$ & $1.23\times$ \\
CFM & SwiGLU, no LayerNorm$^{\ddagger}$ & 360 & $1{,}448{,}548$ ($+1.3\%$) & did not train & n/a & did not train & did not train & $1.24\times$ & n/a \\
CFM & AdaLN-Zero & 176 & $1{,}451{,}236$ ($+1.5\%$) & $+0.75 \pm 0.22$ ($+6.0^{*}$) & $+2.1\%$ & $+0.03 \pm 0.11$ ($+0.5$) & $+6.84 \pm 0.94$ ($+12.6^{*}$) & $1.58\times$ & $1.38\times$ \\
CFM & AdaLN-Zero + SwiGLU & 154 & $1{,}404{,}244$ ($-1.8\%$) & $+0.77 \pm 0.13$ ($+10.5^{*}$) & $+2.2\%$ & $+0.04 \pm 0.10$ ($+0.7$) & $+9.04 \pm 0.99$ ($+15.8^{*}$) & $1.87\times$ & $1.75\times$ \\
CFM & AdaLN-Zero + SwiGLU + bypass & 154 & $1{,}427{,}960$ ($-0.1\%$) & $+0.68 \pm 0.18$ ($+6.4^{*}$) & $+1.9\%$ & $+0.03 \pm 0.07$ ($+0.8$) & $+8.30 \pm 1.18$ ($+12.2^{*}$) & $1.93\times$ & $1.83\times$ \\
CFM & Squeeze-expand & 168 & $1{,}401{,}724$ ($-2.0\%$) & $+0.42 \pm 0.03$ ($+22.1^{*}$) & $+1.2\%$ & $+0.05 \pm 0.04$ ($+2.2$) & $+8.21 \pm 1.00$ ($+14.2^{*}$) & $1.53\times$ & $1.57\times$ \\
\hline
MDN & MLP (baseline) & 512 & $1{,}950{,}328$ & n/a & n/a & n/a & n/a & $1.00\times$ & $1.00\times$ \\
MDN & SwiGLU, no inter-unit LayerNorm & 392 & $1{,}933{,}072$ ($-0.9\%$) & $-1.01 \pm 0.10$ ($-17.7^{*}$) & $-2.8\%$ & $-0.61 \pm 0.21$ ($-4.9^{*}$) & $-6.31 \pm 1.12$ ($-9.7^{*}$) & $1.36\times$ & $1.22\times$ \\
MDN & Squeeze-expand & 216 & $1{,}984{,}680$ ($+1.8\%$) & $-0.17 \pm 0.12$ ($-2.5$) & $-0.5\%$ & $-0.29 \pm 0.39$ ($-1.3$) & $-1.43 \pm 0.92$ ($-2.7$) & $1.48\times$ & $1.45\times$ \\
\hline\hline
\end{tabular}
\end{adjustbox}
\end{table*}

\subsection{CFM Backbones}
\label{sec:cfm_backbones}

All five CFM alternatives that trained give small and seed-consistent improvements over the CFM MLP.
In the $p_T$ skill the paired differences run from $(+0.42 \pm 0.03) \times 10^{-3}$ for squeeze-expand to $(+0.79 \pm 0.16) \times 10^{-3}$ for SwiGLU with LayerNorm, with $|t| \ge 6.0$ for all five.
These gains are $1.2\%$ to $2.2\%$ of the $p_T$ skill of the MLP.
The log-likelihood improves in all five, by $(6.84 \pm 0.94) \times 10^{-3}$ to $(9.19 \pm 0.91) \times 10^{-3}$ nats per jet.
On the mass fraction none of the five differs resolvably from the MLP in $S$ ($|t| \le 2.2$).
SwiGLU with LayerNorm reaches the largest gains at the lowest overhead, $1.35\times$ in training time and $1.23\times$ in sampling time, and the conditioner bypass adds nothing in $S$ and lowers the log-likelihood ($t = -5.8$).
The cause of the gains is unknown.
Normalization and gating may help the optimization, or the plain MLP may be slightly under-trained at 100 epochs, and we trained no MLP with LayerNorm as a control.

\subsection{The Unnormalized SwiGLU and the MDN Backbones}
\label{sec:swiglu_and_mdn_bb}

\begin{figure*}[tp]
\centering
\includegraphics[width=0.49\textwidth]{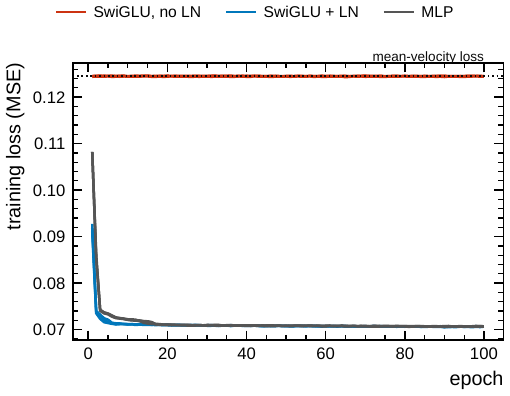}\hfill
\includegraphics[width=0.49\textwidth]{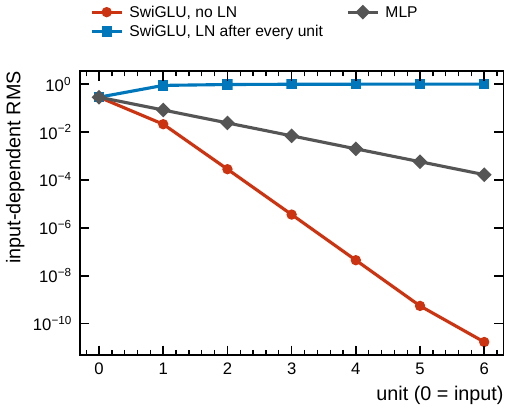}
\caption{\label{fig:bb_swiglu}Left: training flow-matching MSE per epoch for the unnormalized CFM SwiGLU, for SwiGLU with LayerNorm and for the MLP, three seeds each. The dotted line is the analytic loss of always predicting the mean velocity, zero ($0.1245$). Right: input-dependent RMS of the hidden state across a training batch at initialization, before any optimizer step, after units 0 (the input) to 6, for the unnormalized SwiGLU, SwiGLU with a LayerNorm after every unit and the plain MLP. Means over three seeds.}
\end{figure*}

Without a LayerNorm after every unit, the six-layer SwiGLU velocity network does not train on any of the three seeds.
Its training loss stays at $0.1245 \pm 0.0001$ over the last 10 epochs, which is the analytic loss of always predicting the mean velocity, zero (Fig.~\ref{fig:bb_swiglu}, left).
A forward pass at the initial weights, before any optimizer step, shows where the signal goes (Fig.~\ref{fig:bb_swiglu}, right).
A SwiGLU unit multiplies two linear projections, $\mathrm{SiLU}(W_g h) \odot (W_v h)$, so the scale of its output is the product of the scales of the two branches.
The input-dependent part of the hidden state, measured as the RMS across a batch, falls from $0.285$ at the input to $1.71 \times 10^{-11}$ after six units, a factor of $1.7 \times 10^{10}$.
The plain SiLU MLP shrinks it by only $3.4$ to $3.5$ per layer and trains normally.
A parameter-free LayerNorm after every unit keeps it near one ($0.998$ after unit 6) and restores training.

In the MDN family, the SwiGLU backbone trains but overfits.
Its validation NLL is lowest at epochs 30 to 36 and then rises by $0.45 \pm 0.05$ nats by epoch 100, against a rise of $0.018 \pm 0.002$ nats for the MDN MLP.
Even at its best-validation checkpoint it is resolvably worse than the MDN MLP in the $p_T$ and mass skill and in the test log-likelihood.
The cause of the overfitting is unknown.
The MDN squeeze-expand backbone is not resolvably different from the MDN MLP with three seeds.
The gains of a different backbone are small in the CFM and absent in the MDN, so both surrogates keep the plain MLP.

\section{Intended Use and Limitations}
\label{sec:limits}

\paragraph{Which surrogate to use.}
The CFM with independent pairing and the plain MLP is our default when the shapes of the distributions and the physical trends matter, and it can be sampled at 25 midpoint steps.
The MDN is the choice when throughput dominates, if its marginal errors, its leakage outside the matching disk and its mass-trend bias are acceptable and the partons stay inside the training window.
Neither should be used alone for multi-jet observables, where both widen the dijet mass ratio by a factor of $1.22$ to $1.24$, or for partons below 30~GeV.
Above 1~TeV we would use only the CFM.

\paragraph{Scope of the task.}
All models are trained on one sample, the 2016 CMS Open Data \textsc{Pythia}~8 flattened-$\hat{p}_T$ QCD simulation, which we use without generator weights.
Only mutually matched parton-to-jet pairs within $\Delta R < 0.2$ are modeled, so unmatched partons, merged jets, pileup jets and the number of jets per event are outside the task.
The $Z \to q\bar{q}$ transfer covers one $H_T$ bin, and the extrapolation test covers $p_T^{\mathrm{parton}}$ only.

\paragraph{Training and cost.}
Every variant uses the same untuned recipe.
The MDN checkpoints are in effect early-stopped, and the MDN loss includes a variance-calibration penalty that the CFM does not have.
Parameter counts are matched within each family and not between the families.
Sampling times are for eager PyTorch at batch 4096 on one RTX 5060 Ti with the seed-1 checkpoints.
The time to build the conditioner and to reconstruct the jets was measured with the CFM checkpoint, and we add it to the network time of the MDN because these steps do not depend on the model.
CPU timings were not reproducible between runs and are not reported, and we did not time the conventional simulation chain.

\paragraph{Statistics and evaluation.}
Comparisons use three seeds over about 40 metric rows without a correction for multiplicity, and conditional OT at $\beta = 0.6$, 20 and 65 has one seed.
The CRPS is scored for each of the four targets and not with a multivariate proper score, so joint structure is probed only by the FPD, the classifier tests and the HDR coverage.
The Richardson log-likelihood of the CFM assumes first-order convergence in the step size, which we did not test with a third step count.

\paragraph{Untested explanations.}
We ran no intervention to find the cause of the small gains of the CFM backbones, the overfitting of the MDN with SwiGLU, the upward median shift of the $Z \to q\bar{q}$ dijet mass, or the shift of the MDN's weight to a far component above the training range.
That the collapse of the signal stops the unnormalized SwiGLU from training is consistent with the data, but we do not isolate it as the cause.

\section{Conclusion}
\label{sec:conclusion}

We built two surrogates that map a hard-process parton to its reconstructed jet, a conditional flow matching model and a mixture density network, trained them on $8.6$ million matched pairs from CMS Open Data, and measured what each one costs and where it fails.
On one GPU the MDN draws about 2.3 million jets per second and the CFM 16,000 to 64,000.
The two tie in conditional CRPS skill.
The CFM matches the truth-vs-truth floors on every per-jet trend test, places $0.6\%$ of its samples outside the matching disk and degrades slowly out to the end of the sample at 6.48~TeV.
The MDN samples $36$ to $143$ times faster, at the cost of marginals at $4.7$ to $6.0$ times the floor, a resolved mass-trend bias, $2.6\%$ of the samples outside the disk and a breakdown above 2 to 3~TeV.

Neither model carries the correlations between the jets of an event.
Both widen $m_{jj}/m_{q\bar{q}}$ by $1.24\times$ on zero-shot $Z \to q\bar{q}$ and by $1.22\times$ on QCD, and both put the dijet mode at $m_Z$ with an upward median shift of $1.9$ to $2.3$~GeV whose cause is unknown.
Optimal-transport pairings remove conditioning along the axes that are not binned, and none is resolvably better than independent pairing.
Global calibration misses a partial loss, whereas the PIT calibration within cells catches each failure along the axis it lost.
Normalized CFM backbones give gains of $1.2\%$ to $2.2\%$ of the $p_T$ skill, and a SwiGLU network without normalization does not train.

Open directions include a calibration from reconstructed jets to partons that maximizes the exact likelihood of the MDN over the unknown parton kinematics, a classifier for the matching efficiency and for pileup and unmatched jets, a scan in the size of the training set, and a conditional generative model in the reverse direction, from the reconstructed jet to the parton, for unfolding.

\section*{Data Availability}

The training and evaluation data are public CMS Open Data simulations, records 63168 and 74912~\cite{cms_collaboration_qcd_pt-15to7000_tunecp5_flat2018_13tev_pythia8runiisummer20ul16nanoaodv9-106x_mcrun2_asymptotic_v17-v1nanoaodsim_2024, cms_collaboration_zjetstoqq_ht-200to400_tunecp5_13tev_madgraphmlm-pythia8_2024}.
The code, the run configurations and the trained checkpoints are available on \href{https://github.com/NotArsenic/Fast-Scalable-Generative-AI-Surrogates-for-Parton-to-Reconstructed-Jet-simulation-Release}{GitHub}, and the saved evaluation samples (44 of the 45 trained runs) are attached to its \href{https://github.com/NotArsenic/Fast-Scalable-Generative-AI-Surrogates-for-Parton-to-Reconstructed-Jet-simulation-Release/releases/tag/v1.0}{v1.0 release}.

\section*{AI Use Disclosure}

We used AI tools as a coding assistant, for debugging and for copy editing of the manuscript.
The study design, the choice of models, architectures and experiments, and the interpretation of the results are the authors' own, and the authors take full responsibility for the content of this paper.

\begin{acknowledgments}
This work is the result of C.D.'s undergraduate research internship.
We thank the CMS Collaboration for making the Monte Carlo simulation samples used in this work publicly available through the CERN Open Data Portal.
\end{acknowledgments}

\appendix
\section{Dataset Details}
\label{app:data}

\subsection{Selection and Splits}
\label{app:data_splits}

The QCD sample is a 2016 post-VFP simulation in 27 files of the NanoAODv9 format~\cite{rizzi_further_2019}.
The partons are taken from the generator record.
We keep quarks with $|\mathrm{pdgId}| \in \{1, 2, 3, 4, 5\}$ and gluons with $\mathrm{pdgId} = 21$ that have outgoing hard-process status ($\mathrm{status} = 23$) and the \texttt{fromHardProcess} flag (bit 8 of the status flags) and lie in $10 < p_T < 8000$~GeV, and from these we take the two with the highest $p_T$ in each event.
The reconstructed jets are built from charged-hadron-subtracted particle-flow candidates~\cite{sirunyan_particle-flow_2017} (AK4 PF CHS).
We require $|\eta^{\mathrm{jet}}| < 2.4$ and the tight jet ID ($\mathrm{jetId} \ge 2$), and jets with $p_T^{\mathrm{jet}} < 50$~GeV must also pass at least the loose pileup jet ID~\cite{cms_collaboration_pileup_2020} ($\mathrm{puId} \ge 1$).
Our companion study~\cite{dumbre_estimating_2026} summarizes this selection in its Sec.~3 as $p_T^{\mathrm{jet}} > 50$~GeV with $\mathrm{puId} \ge 1$ for all jets.
Both studies use the same converter, which applies no jet $p_T$ cut beyond the 15~GeV threshold of the NanoAOD jet collection and requires $\mathrm{puId} \ge 1$ only below 50~GeV.
For each selected jet we find the closest selected parton in $\Delta R$, and for that parton we find the closest selected jet.
A pair is accepted when the two searches point back to each other and $\Delta R(\mathrm{jet}, \mathrm{parton}) < 0.2$.

The conversion gives $22{,}547{,}525$ pairs, whose partons span $14.6 < p_T^{\mathrm{parton}} \le 6480$~GeV.
The training window leaves $10{,}762{,}724$ pairs, and removing ten with a non-positive matched generator-jet mass leaves $10{,}762{,}714$ pairs in $7{,}125{,}749$ events, of which $3{,}488{,}784$ contain one matched jet and $3{,}636{,}965$ contain two.
The stored generator weights span about six orders of magnitude and are never read by training or evaluation.
In the training split the number of true pileup interactions has a median of 21, a 1\% to 99\% range of 9 to 38 and a maximum of 71.
In $y_3$ the jet mass is clipped at $10^{-4}$~GeV before the logarithm is taken, and the clip never acts, since the lightest selected jet has $m_{\mathrm{jet}} = 0.27$~GeV.

The events are split with the key $(\mathrm{run}, \mathrm{luminosityBlock}, \mathrm{event})$.
The test sets contain $1{,}076{,}283$ (seed 1), $1{,}076{,}366$ (seed 2) and $1{,}077{,}172$ (seed 3) jets, from $712{,}574$ events each, and every run of a seed uses that seed's test set.

\subsection{The \texorpdfstring{$Z \to q\bar{q}$}{Z to qq-bar} Record}
\label{app:data_z}

The zero-shot sample of Sec.~\ref{sec:zeroshot} is record 74912, a \texttt{ZJetsToQQ} sample with 21 files and $7{,}285{,}673$ events.
It comes from the same campaign as the QCD sample, with the same global tag, run period, conditions and pileup premix, and it differs in the version of the processed dataset, the generator and the single $H_T$ bin.
A second converter writes the same columns and applies the same jet selection as for the QCD sample.
Its partons are the two $Z$ daughters (status 23, $|\mathrm{pdgId}| \in \{1, \dots, 5\}$, mother $Z$) and not the two leading partons, because in this sample, which has extra matrix-element jets, the leading-$p_T$ rule picks the $Z$ quarks in only about 1.5\% of the events.
No $Z$ event was in any training split, and each checkpoint uses its own QCD standardization.
The mass of the parton pair, which is the input of the models, peaks at the $Z$ mass.
A truncated unbinned Breit-Wigner fit gives a pole mass of $91.16$~GeV and a width of $2.59$~GeV, against the PDG values of $91.19$ and $2.50$~GeV~\cite{takahashi_review_2026}.
The lineshape is not exactly a Breit-Wigner at this statistics, so the fitted values are descriptive.

\section{Backbone Architectures}
\label{app:arch}

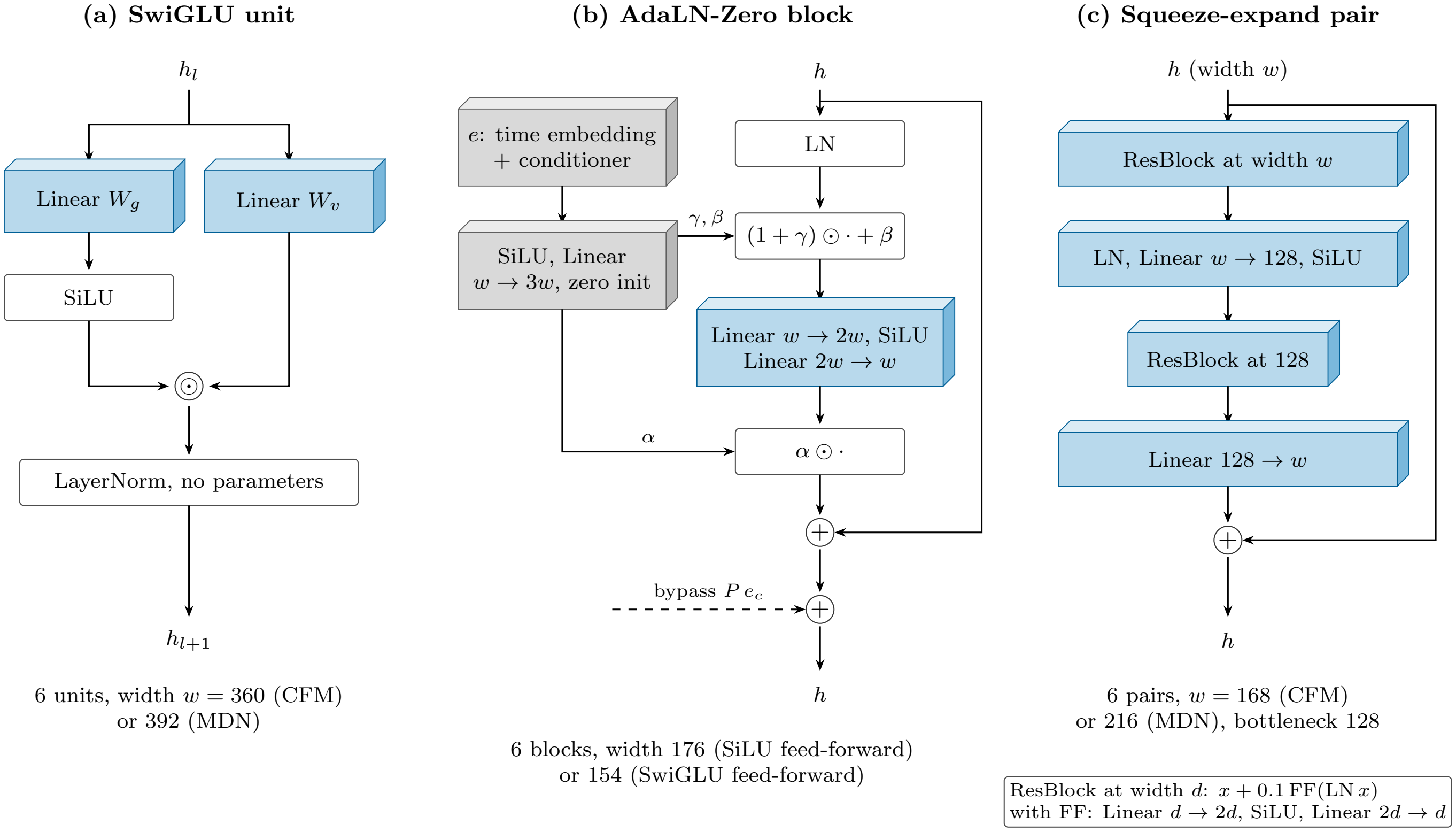
\begin{figure*}[tp]
\centering
\resizebox{\textwidth}{!}{%
\begin{tikzpicture}[x=1mm,y=1mm,arr/.style={-{Stealth[length=1.5mm]}, semithick},
  fn/.style={draw=black!70, rounded corners=1.5pt, fill=white, font=\footnotesize, inner sep=2pt, align=center, minimum height=6mm},
  op/.style={draw=black!80, circle, inner sep=0.3pt, font=\small, fill=white}]

\begin{scope}
\node[font=\small\bfseries] at (27,108) {(a) SwiGLU unit};
\node[font=\footnotesize] at (27,101) {$h_l$};
\draw[semithick] (27,98.5) -- (27,94);
\draw[arr] (27,94) -| (14,89);
\draw[arr] (27,94) -| (40,89);
\slab{3}{80}{22}{8}{cfmblue}{Linear $W_g$}
\slab{29}{80}{22}{8}{cfmblue}{Linear $W_v$}
\draw[arr] (14,80) -- (14,75);
\node[fn, minimum width=22mm] at (14,71.5) {SiLU};
\draw[arr] (14,68.5) |- (24.4,60);
\draw[arr] (40,80) |- (29.6,60);
\node[op] at (27,60) {$\odot$};
\draw[arr] (27,57.4) -- (27,51);
\node[fn, minimum width=44mm] at (27,47.5) {LayerNorm, no parameters};
\draw[arr] (27,44.5) -- (27,30);
\node[font=\footnotesize] at (27,27) {$h_{l+1}$};
\node[font=\footnotesize, align=center] at (27,18) {6 units, width $w = 360$ (CFM)\\or 392 (MDN)};
\end{scope}

\begin{scope}[shift={(62,0)}]
\node[font=\small\bfseries] at (33,108) {(b) AdaLN-Zero block};
\slab{0}{86}{27}{10}{inputgrey}{$e$: time embedding\\+ conditioner}
\draw[arr] (13.5,86) -- (13.5,81);
\slab{0}{70}{27}{10}{inputgrey}{SiLU, Linear\\$w \to 3w$, zero init}
\node[font=\footnotesize] at (47,101) {$h$};
\draw[arr] (47,98.5) -- (47,95);
\node[fn, minimum width=22mm] at (47,91.5) {LN};
\draw[arr] (47,88.5) -- (47,83);
\node[fn, minimum width=22mm] (mod) at (47,79.5) {$(1 + \gamma) \odot \cdot + \beta$};
\draw[arr] (28.5,79.5) -- node[above, font=\scriptsize] {$\gamma, \beta$} (mod.west);
\draw[arr] (47,76.5) -- (47,71);
\slab{31}{60}{32}{10}{cfmblue}{Linear $w \to 2w$, SiLU\\Linear $2w \to w$}
\draw[arr] (47,60) -- (47,55);
\node[fn, minimum width=22mm] (gate) at (47,51.5) {$\alpha \odot \cdot$};
\draw[arr] (13.5,70) |- node[above, pos=0.75, font=\scriptsize] {$\alpha$} (gate.west);
\draw[arr] (47,48.5) -- (47,43.2);
\node[op] (res) at (47,41) {$+$};
\draw[arr] (47,97) -- (68,97) -- (68,41) -- (res.east);
\draw[arr] (47,38.8) -- (47,33.2);
\node[op] (byp) at (47,31) {$+$};
\draw[arr, dashed] (20,31) -- node[above, font=\scriptsize] {bypass $P\,e_c$} (byp.west);
\draw[arr] (47,28.8) -- (47,23);
\node[font=\footnotesize] at (47,20) {$h$};
\node[font=\footnotesize, align=center] at (33,11) {6 blocks, width 176 (SiLU feed-forward)\\or 154 (SwiGLU feed-forward)};
\end{scope}

\begin{scope}[shift={(136,0)}]
\node[font=\small\bfseries] at (26,108) {(c) Squeeze-expand pair};
\node[font=\footnotesize] at (26,101) {$h$ (width $w$)};
\draw[arr] (26,98.5) -- (26,94);
\slab{4}{86}{44}{7}{cfmblue}{ResBlock at width $w$}
\draw[arr] (26,86) -- (26,81);
\slab{4}{73}{44}{7}{cfmblue}{LN, Linear $w \to 128$, SiLU}
\draw[arr] (26,73) -- (26,68);
\slab{13}{60}{26}{7}{cfmblue}{ResBlock at 128}
\draw[arr] (26,60) -- (26,55);
\slab{4}{47}{44}{7}{cfmblue}{Linear $128 \to w$}
\draw[arr] (26,47) -- (26,42.2);
\node[op] (res) at (26,40) {$+$};
\draw[arr] (26,96.5) -- (53,96.5) -- (53,40) -- (res.east);
\draw[arr] (26,37.8) -- (26,30);
\node[font=\footnotesize] at (26,27) {$h$};
\node[font=\footnotesize, align=center] at (26,18) {6 pairs, $w = 168$ (CFM)\\or 216 (MDN), bottleneck 128};
\node[fn, align=left, font=\scriptsize] at (26,6) {ResBlock at width $d$: $x + 0.1\,\mathrm{FF}(\mathrm{LN}\,x)$\\with $\mathrm{FF}$: Linear $d \to 2d$, SiLU, Linear $2d \to d$};
\end{scope}
\end{tikzpicture}}
\caption{\label{fig:backbones}The blocks of the backbone ablation, with the update rules of App.~\ref{app:arch}. (a) A SwiGLU unit, which replaces each Linear and SiLU layer of the MLP. The CFM version puts a parameter-free LayerNorm after every unit and does not train without it, and the MDN version has no LayerNorm between units. (b) An AdaLN-Zero block of the CFM. The joint conditioning $e$ sets a scale $\gamma$, a shift $\beta$ and a gate $\alpha$ through a zero-initialized layer, the skip connection adds the input back, and the bypass variant adds a zero-initialized projection $P\,e_c$ of the conditioner embedding after every block (dashed). In the SwiGLU variants the feed-forward is a SwiGLU unit of width $2w$ followed by a Linear layer back to $w$. (c) A squeeze-expand pair, with affine LayerNorms in the ResBlocks. Each network stacks six blocks between an input layer and an output head as in Fig.~\ref{fig:architectures}, except that the AdaLN-Zero network projects only $x_t$ at its input and ends with a modulated LayerNorm.}
\end{figure*}

Table~\ref{tab:backbones_results} gives the widths of the backbones.
Here we write down the update rules, with $h$ the hidden state, $w$ the width and $\mathrm{LN}$ a LayerNorm without parameters unless stated otherwise, and Fig.~\ref{fig:backbones} draws one block of each.
For each variant the width is chosen by bisection over multiples of 8, and by hand for the two AdaLN-Zero + SwiGLU variants.

\paragraph{SwiGLU with LayerNorm.}
Each unit replaces a Linear and SiLU layer by
\begin{equation}
    h_{l+1} = \mathrm{LN}\bigl[\mathrm{SiLU}(W_g h_l) \odot (W_v h_l)\bigr],
\end{equation}
where $W_g$ and $W_v$ map the state to width $w = 360$ (from 158 inputs for the first unit).
Without the outer $\mathrm{LN}$ this is the unnormalized SwiGLU that does not train.

\paragraph{AdaLN-Zero.}
Let $e$ be the joint conditioning vector, the sum of the time embedding and the output of the conditioner encoder.
A zero-initialized linear map of $\mathrm{SiLU}(e)$ gives a scale $\gamma$, a shift $\beta$ and a gate $\alpha$ in each of the six blocks, and
\begin{equation}
    h \leftarrow h + \alpha \odot \mathrm{FF}\bigl((1 + \gamma) \odot \mathrm{LN}(h) + \beta\bigr),
\end{equation}
with $\mathrm{FF}(u) = W_2\,\mathrm{SiLU}(W_1 u)$ and $W_1 \colon w \to 2w$, $W_2 \colon 2w \to w$.
In the SwiGLU variant the feed-forward sublayer is a SwiGLU one.
A modulated final LayerNorm and a zero-initialized output head follow the last block.

\paragraph{Physics bypass.}
After every AdaLN-Zero block, the hidden state receives a direct term $h \leftarrow h + P\,e_c$.
Here $e_c$ is the conditioner embedding without the time embedding and $P$ a bias-free linear map that starts at zero.

\paragraph{Squeeze-expand.}
Each of the six pairs applies a residual block at width 168, a LayerNorm and a Linear and SiLU layer from 168 to 128, a residual block at width 128 and an expansion back to 168, and adds the result to the input of the pair.
The residual blocks have affine LayerNorms and a residual scale of 0.1.

\paragraph{MDN backbones.}
The MDN SwiGLU backbone ($w = 392$) replaces the six hidden layers with SwiGLU units without a LayerNorm between units, and keeps only the final affine LayerNorm before the heads.
The MDN squeeze-expand backbone ($w = 216$, bottleneck $128$) is built from six bottleneck residual pairs, and in both MDN variants the three output heads have hidden width $w/2$ ($196$ and $108$).

\section{Hyperparameters and Compute}
\label{app:hyper}

Table~\ref{tab:recipe} collects the settings of Sec.~\ref{sec:models}.
In the MDN, weight decay is not applied to the three output heads.
In the AdaLN-Zero CFM variants, biases, normalization parameters, the conditioner encoder and the physics bypass are exempted from weight decay.
The diagonal entries of the MDN Cholesky factors pass through a softplus with a per-target minimum of $(0.01, 0.005, 0.005, 0.01)$ and a cap of $10$.

\begin{table*}[tp]
\caption{\label{tab:recipe}The training and evaluation settings shared by all runs.}
\begin{ruledtabular}
\footnotesize
\begin{tabular}{p{0.2\textwidth}p{0.7\textwidth}}
Setting & Value \\
\hline
Optimizer & AdamW, weight decay $10^{-5}$ (exemptions in the text) \\
Peak learning rate & $6 \times 10^{-4}$, linear warmup over 2,000 steps, cosine decay to 0 \\
Batch size and steps & 16,384; 525 steps per epoch, 100 epochs, 52,500 steps \\
Gradient clipping, EMA & global norm 1.0; no EMA \\
Precision & FP32, TensorFloat-32 off \\
Checkpoint & lowest validation loss (CFM: flow-matching MSE; MDN: NLL at $\tau = 1$) \\
CFM & linear path, $\sigma_{\min} = 0$; time embedding of 64 frequencies; midpoint solver, 100 steps \\
MDN & $K = 8$ components, full covariance; $\lambda_{\mathrm{calib}} = 0.1$; $\tau$ annealed from 1.5 to 1.0 over 50 epochs \\
OT couplings & exact assignment on chunks of 256 rows, 8 solver threads; conditional OT at $\beta \in \{0.6, 5, 20, 65\}$ \\
Evaluation & 50 samples for each of the first 50,000 test jets; HDR with $20{,}000 \times 20$ (CFM, 50-step ODE density) and $100{,}000 \times 50$ (MDN) \\
Seeds & 1, 2, 3 (each seed has its own event split) \\
\end{tabular}
\end{ruledtabular}
\end{table*}

The study has $48$ cataloged runs.
They are 39 CFM runs (3 baseline MLP, 12 minibatch and binned OT, 6 conditional OT, 15 trained backbone runs, and 3 unnormalized SwiGLU runs) and 9 MDN runs (3 baseline MLP and 6 backbone runs).
On a single NVIDIA RTX 5060 Ti GPU (16~GB) with an Intel Core i7-14700 CPU (8 threads for the exact OT solver), the 48 runs took $48.1$~GPU-hours including each run's end-of-training evaluation, or $40.8$~GPU-hours for the training epochs alone.
The sampling times of Sec.~\ref{sec:cost} were measured with no other process on the GPU.

\section{Coupling Details}
\label{app:coupling}

\paragraph{Selecting $\beta$.}
Before training any conditional OT run, we measured how much each value of $\beta$ re-pairs on six training batches.
The values $0.6$, $5$, $20$ and $65$ re-pair about $90\%$, $50\%$, $20\%$ and $5\%$ of the rows, against $99.6\%$ for minibatch OT.
After seed 1 had been trained for each, we chose the smallest $\beta$ whose validation skill $S$ is at most $0.002$ below that of independent pairing on both the $p_T$ response and the mass fraction.
The validation probe uses the first $20{,}000$ validation jets with 20 samples and 20 midpoint steps, averaged over the last 10 epochs.
The value $\beta = 0.6$ lies $0.013$ below independent pairing in $S$ on the $p_T$ response and $0.078$ on the mass, so $\beta = 5$ is the smallest that qualifies, and it received seeds 2 and 3.
The rule looks only at the validation CRPS, and Sec.~\ref{sec:cpl_skill} shows that $\beta = 5$ is still resolvably worse than independent pairing on other metrics.

\paragraph{Partners.}
With flavor bins no re-paired row has a partner of another flavor group.
With $p_T^{\mathrm{parton}}$ bins the mean $|\Delta \ln p_T^{\mathrm{parton}}|$ to the partner drops to $0.071 \pm 0.001$, from $0.972 \pm 0.007$ for minibatch OT and $0.971$ for a random partner, while $50.7 \pm 0.6\%$ of the re-paired rows still have a partner of another flavor group.
At $\beta = 5$, $0.8 \pm 0.1\%$ of the re-paired rows cross flavor groups.
These $\pm$ are over six training batches and not over seeds.

\paragraph{Log-likelihood and loss.}
Relative to independent pairing the log-likelihood is lower by $(41.5 \pm 0.5) \times 10^{-3}$ to $(323.8 \pm 2.5) \times 10^{-3}$ nats per jet for minibatch OT and the three binned couplings, and by $(2.3 \pm 0.8) \times 10^{-3}$ for $\beta = 5$.
The validation flow-matching loss cannot be used for this comparison, because OT lowers it by construction.
It is $0.0100$ for minibatch OT and $0.0706 \pm 0.0001$ for independent pairing.

\begin{figure*}[tp]
\centering
\includegraphics[width=0.49\textwidth]{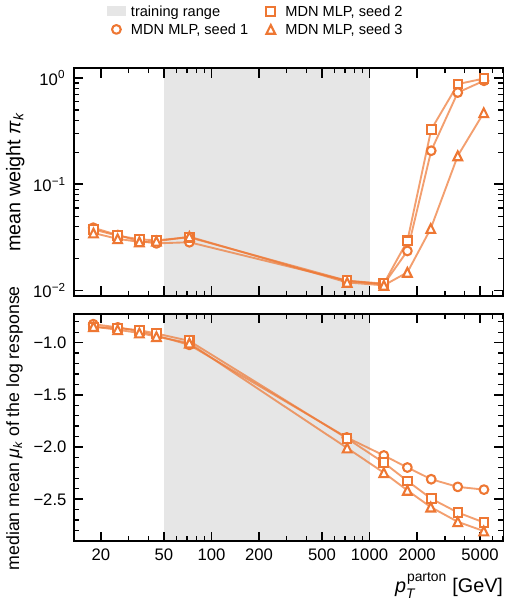}\hfill
\includegraphics[width=0.49\textwidth]{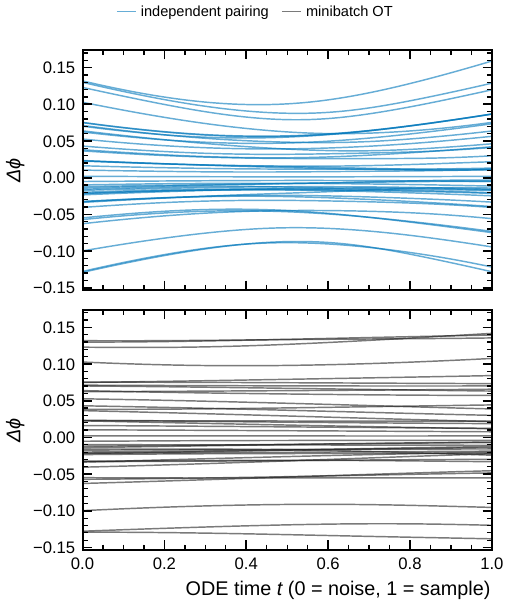}
\caption{\label{fig:internals}Model internals. Left: the MDN component that takes over above the training window, for each seed (hollow markers), with its mean weight (top) and the median over the jets of a slice of its mean log response $\mu_k$ (bottom). In each seed it is the component with the largest weight in the 4500 to 7000~GeV slice, followed through all slices of Fig.~\ref{fig:extrapolation}, and the gray band is the training range. Right: sampling paths of the CFM MLP in $\Delta\phi$, the target where the two couplings differ most, from the noise ($t = 0$) to the sample ($t = 1$), for independent pairing (top) and minibatch OT (bottom), for the same 40 test jets and noise draws of seed 1 with 100 midpoint steps.}
\end{figure*}

\section{Metric Estimators}
\label{app:tables}

\paragraph{CRPS and its floor.}
For each target we use the fair ensemble estimator of the CRPS~\cite{ferro_fair_2014} with $m = 50$ samples $x_1, \dots, x_m$ per jet and truth $y$,
\begin{equation}
    \mathrm{CRPS} = \frac{1}{m} \sum_{i=1}^{m} |x_i - y| - \frac{1}{2m(m-1)} \sum_{i=1}^{m} \sum_{j=1}^{m} |x_i - x_j|,
    \label{eq:crps_fair}
\end{equation}
averaged over the first 50,000 test jets.
The floor is the same score for a forecast that draws from the global marginal of the target, $\tfrac{1}{2}\,\mathbb{E}|Y - Y'|$ with $Y$ and $Y'$ independent draws from the truth, computed exactly over all pairs of the same 50,000 jets.

\paragraph{Log-likelihood.}
The MDN log-likelihood is the exact mixture log-density.
For the CFM we integrate the reverse ODE with the exact divergence at 100 and 200 steps on the first 100,000 test jets and report the Richardson extrapolation $2\,\mathrm{LL}_{200} - \mathrm{LL}_{100}$.
We compare the log-likelihood only within a family.

\paragraph{Calibration.}
The HDR coverage is the expected coverage of Hermans et al.~\cite{hermans_trust_2021}, applied to $p(y \mid c)$.
It uses the rank of the log-density of the truth among the log-densities of the model's own samples.
The maximum deviation is the largest difference between empirical and nominal coverage over the levels from 5\% to 95\%.
Across families we compare it only at the matched size of 20,000 jets with 20 samples, with an ODE density at 50 steps for the CFM and the exact density for the MDN.
The calibration within cells is defined in Sec.~\ref{sec:cpl_metrics}. It ranks the truth among 49 of the 50 samples of the first 50,000 test jets, and the remaining sample, used in place of the truth, sets the floor.

\paragraph{Two-sample tests.}
$W_1$ and the binned Kullback-Leibler (KL) divergence compare one sample per test jet with the test truth for each target.
The FPD and the classifier test follow Kansal et al.~\cite{kansal_evaluating_2023}, on the four targets alone or on the targets together with the three scalar conditioning variables ($\ln p_T^{\mathrm{parton}}$, $|\eta^{\mathrm{parton}}|$ and \texttt{nTrueInt}).
The FPD extrapolates the Fr\'echet distance at 20,000 to 50,000 jets linearly in $1/N$ to an infinite sample, and we solve this fit exactly as a least-squares problem with a non-negative intercept and slope.
Only the versions that include the conditioning can see lost conditioning, since the \texttt{Marginal} sampler passes the others.

\section{Model Internals}
\label{app:internals}

The two figures of this appendix come from the checkpoints and not from the stored samples.
For the MDN we evaluate the mixture weights, means and Cholesky factors of each seed on the jets of every $p_T^{\mathrm{parton}}$ slice of Sec.~\ref{sec:extrapolation} and on the first 10,000 test jets (Fig.~\ref{fig:internals}, left).
For the CFM we integrate the velocity field of every coupling with three seeds over 100 midpoint steps on the first 10,000 test jets of the seed, from one noise draw that all checkpoints share, and measure the straightness of Sec.~\ref{sec:cpl_steps} (Fig.~\ref{fig:internals}, right).

\FloatBarrier

\makeatletter\if@filesw\immediate\write\@auxout{\string\citation{apsrev4-2Control}}\fi\makeatother
\bibliography{main}

\end{document}